\documentclass[aps,prl,reprint,superscriptaddress]{revtex4-2}
\usepackage{amsmath}
\usepackage{amssymb}

\usepackage{graphicx}
\usepackage{hyperref}
\begin{document}

%\preprint{}

\title{An analytically tractable spiking neuron model with \\ tunable bandwidth and efficiency of population coding}


\author{Wei Wei}
\affiliation{Max Planck Institute for Dynamics and Self-Organization, Göttingen,
Germany}
\affiliation{Bernstein Center for Computational Neuroscience, Göttingen}
\author{Andreas Neef}
\affiliation{Max Planck Institute for Dynamics and Self-Organization, Göttingen,
Germany}
\affiliation{Göttingen Campus Institute for Dynamics of Biological Networks, Göttingen,
Germany}
\affiliation{Faculty of Physics, Georg-August-Universität Göttingen, Göttingen, Germany}
\affiliation{Bernstein Center for Computational Neuroscience, Göttingen}

\author{Fred Wolf}
\affiliation{Max Planck Institute for Dynamics and Self-Organization, Göttingen, Germany}
\affiliation{Göttingen Campus Institute for Dynamics of Biological Networks, Göttingen, Germany}
\affiliation{Faculty of Physics, Georg-August-Universität Göttingen, Göttingen, Germany}
\affiliation{Cluster of Excellence "Multiscale Bioimaging: from Molecular Machines to Networks of Excitable Cells" (MBExC), University of Göttingen, Göttingen, Germany}
\affiliation{Bernstein Center for Computational Neuroscience, Göttingen}
 
%\thanks{}
%\affiliation{}

%\date{\today}

\begin{abstract}
Cortical neurons can transmit fast changing signals efficiently and faithfully
at the level of cortical populations. Experiments have firmly established that in many neuron populations
the cutoff frequencies of such population codes are much higher than
the reverse membrane time constants or the average firing rates of
individual neurons. Previous numerical and biophysical studies demonstrate  that
the dynamics of action potential (AP) initiation plays a pivotal
role in shaping bandwidth and efficiency of dynamical population coding. Here we introduce an
analytically solvable spiking neuron model constructed to support understanding the
influence of AP onset dynamics on the operation of cortical populations and recurrent circuits. 
The stationary and linear responses are obtained analytically in the limit of short synaptic current time constants. 
We introduce a novel spike time renormalization
procedure, by which the response functions become independent of the absorbing boundary at the formal spike threshold.
We show that by this renormalization  
all known artifacts induced by the absorbing boundary are eliminated. The model exhibits a novel 
exponential decay of the transmission functions that enables rigid control over the presence or absence of high frequency components in the populations output firing rate. We further characterize correlation gain by calculating
the correlation of the spike trains of pairs of model neurons
receiving weakly correlated common input. Fast AP initiation can enhance
the high frequency part of the cross-spectrum and sharpen and increase
the peak of the correlation function. Peak correlations
also increase with mean firing rate. Our results corroborate the role of AP
onset dynamics as a key determinant of the signal encoding
capacity of cortical population codes.
\end{abstract}

%\keywords{}

\maketitle


\section*{Introduction}
Cortical neurons frequently operate in a low firing rate regime (see e.g.
\cite{Deweese2003}). In general a strong degree of irregularity in
the spike trains is observed and responses of individual neurons to
repeated sensory stimuli show large variability from trial to trial \cite{Softky1993,
Shadlen1998, Deweese2003}. These characteristics limit the signal
encoding ability of individual neurons. Neuronal circuits, however,
are able to function on fast timescapes and can process time-varying signals
rapidly as observed in behavioral experiments
\cite{Populin1998,Vanrullen2001,Stanford2010}. 
%For example, monkeys are able to discriminate different colors in less than 30 ms\cite{Stanford2010}.  
It is generally assumed that populations of neurons are typically involved in encoding fast changing signals through the population average firing rate,  called dynamical population encoding \cite{Knight1972a}.

The firing rate of a neuronal population receiving noisy
inputs can phase lock to a time-changing signal, although the  encoding bandwidth of a single neuron is limited by the average firing
rate and the time constant of the passive membrane
\cite{Knight1972a, Gerstner2000}. In dynamical response models of 
neuronal populations, each neuron receives an independent
realization of a Gaussian random noise modeling the large amount of
background synaptic inputs, superimposed on the common input signal. 
The input
signal to a population of neurons, embedded in a larger circuit
can be encoded into two qualitatively distinct channels: the mean
input and the amplitude of its temporal fluctuations. Both of the
two input modalities can be important considering the
balanced state in the cortex which especially strengthen the
possible role played by a noise modulation
\cite{Somplinsky1996,Somplinsky1998}. For signals that moderately modulate the populations average firing rate, the
instantaneous firing rate of the population will represent the waveform
of an input signal with a fixed phase shift, and  linear response
theory can be used to examine the quality and features of the resulting dynamic population encoding. 
The linear dynamical response is thus an important characteristic of the dynamics of a population of neurons. It is also of great importance for collective dynamics as it provides the basis for the self-consistent
mean field theory of recurrent neuronal circuits (see e.g.
\cite{Geisler2005}) and determines also the pair correlation of
spike trains of neurons induced by a common noisy input
\cite{Shea-Brown2008, Lindner2009}.

Dynamical response of a neuronal population is sensitive to details
of action potential (AP) initiation of individual neurons. Numerical
studies of conductance-based models and nonlinear integrate-and-fire
(IF) models suggested that the details of AP initiation have
important influence on the dynamical response and there is a finite
bandwidth in the transmission function
\cite{Fourcaud2003,Fourcaud2005,Naundorf2005}. What is missing is an
analytical solvable model which provides a direct relation between
the AP initiation and the dynamical response. In neuron models for
which the AP generation process is simplified to an absorbing
boundary, like the leaky IF (LIF) model, artifactual high frequency
behavior dominates the linear response in both signal encoding
paradigms \cite{Brunel2001,Lindner2001}. Specially, the linear
response to noise coded signals in the LIF model has an
unattenuated transmission function even for a white noise, which
provides the simplest paradigm for the general fast response of a
population of neurons. This can be seen directly in the
Fokker-Planck equation formalism, since the change of the firing
rate is directly proportional to the change in the noise level.
We will show that the response behavior of the LIF model can be re-explained as from an
infinite fast AP initiation speed, and is free from the artifacts
due to the absorbing boundary.

Independently, recent experiments raise the urgency of gaining a
precise understanding between the AP initiation of single neurons
and their dynamical response. K\"{o}ndgen et al. observed that the
transmission functions of layer 5 pyramidal neurons for noisy
sinusoidal signals do not decay until about 200 Hz
\cite{Kondgen2008}. Later experiments confirmed such high cutoff
frequencies for signals encoded in both the mean input current and
noise strength \cite{Boucsein2009, Tatjana2011, maxim2013}, and also for
cortical neurons in layer 2/3 \cite{Higgs2009, Tatjana2011}. In an
early experiment fast response properties were observed for a
step change in the stimuli \cite{Silberberg2004}. Previous
theoretical studies of biophysical neuron models, however, predicted
cutoff frequencies of the order of the average firing rate or the
inverse membrane time constant (below 20 Hz)\cite{Fourcaud2003,Fourcaud2005,Naundorf2005},
much lower than the experimentally observed values. The origin of the
high cutoff frequencies found in cortical neurons is currently not
well understood.

Previously, an analytically solvable model which explicitly
describes the dynamical AP initiation process has been introduced to
investigate the relation between the AP onset rapidness and the
cutoff frequency in the dynamical response of a population of
neurons  \cite{wei_wolf2012}. A direct experimental characterization of the relationship between AP onset rapidness and response speed has been performed in \cite{maxim2013}.
%(Fig. \ref{fig_exp}).
%%%%%%%%%%%%%%%%%%%%%%%%%%%%%%%%%%%%%%%%%%%%%%%%%
%\begin{figure}[!ht]
% \begin{center}
% \includegraphics[width=0.45\textwidth]{./figures/Wei_Fig_01_Cells_v2.png}
%\end{center}
% \caption{\label{fig_exp}
%{\bf Decreased speed of the population firing rate response in neurons with artificially slowed down onset of action potentials. }
%A, Waveforms and phase-plots of action potentials recorded in a rat cortical neuron in control (red) and in low-sodium medium, which leads to slowing down of AP onset dynamics (blue).
%B, Population firing rate responses to current steps immersed in fluctuating current in control (top, red) and in low-sodium medium (bottom, blue).}
%\end{figure}
%%%%%%%%%%%%%%%%%%%%%%%%%%%%%%%%%%%%%%%%%%%%%%%%%
%The AP onset rapidness was experimentally adjusted by tuning the medium sodium concentration (Fig. \ref{fig_exp}A), and it was found that the response speed to a step change in the mean input is much faster for neurons with larger AP onset rapidness (Fig. \ref{fig_exp}B).  
One important advantage of the model introduced in \cite{wei_wolf2012} is that artifacts
induced by the absorbing boundary can be separated out
mathematically, isolating the physically meaningful part of the
response function. Here we will pay special attention to
the absorbing boundary assigned and introduce a formal procedure,
viz. a renormalization of the spike time, to eliminate the boundary
dependence and therefore the boundary induced artifacts in the linear response. We will also
present a detailed investigation of the asymptotic properties of dynamical response of the
model neurons.

Correlation is an important feature in neuronal activity, whose
origin and properties have been warmly discussed recently
\cite{Salinas2001,Schneidman2006,Pillow2008,Ostojic2009,Renart2010}.
Common inputs to a population of neurons can be transferred into
correlated outputs \cite{Schneidman2006, Rocha2007}.  It was
observed that the output correlation increases with the firing rate
of individual neurons when the common noisy input is weak, and
largely insensitive to the firing rate for strong common inputs
\cite{Rocha2007,Shea-Brown2008,Tchumatchenko2010}. The stimulus
induced correlation is directly related to the linear response
function in the weak common input regime
\cite{Shea-Brown2008,Lindner2009}. Theoretical works using the LIF
model \cite{Shea-Brown2008} or the threshold model assuming the membrane potential as a
Gaussian random variable \cite{Tchumatchenko2010} show consistent results with experiments. In \cite{Lindner2009},
three IF models were compared for their linear response and spike
train correlations. The impact of synaptic time constant on spike train correlation was investigated theoretically using the LIF model \cite{bote2006,bote2008}. Here we will characterize the impact of AP onset
rapidness of individual neurons on the spike train correlation of
two model neurons receiving a weak common noisy input.

\section*{Models and Methods}

\subsection*{Models} We define the $r-\tau$ model by the following Langevin equation
\begin{eqnarray}\label{lag1}
\tau\dot{v}&=&f(v)+\mu+\sigma\eta(t)\;,
\end{eqnarray}
with
\begin{eqnarray}
f(v)&=&\left\{ \begin{aligned} &-v\;,\qquad -\infty<v \le v_0\\
&r(v-v_t) \;,\;\;\; v_0<v\le v_b
\end{aligned}
\right.
\end{eqnarray}
where $v$ is the membrane potential (MP) relative to the resting
potential, $\tau$ is the membrane time constant and $\mu$ is the
mean input current. Here $\eta(t)$ is a Gaussian white noise which
satisfies
\begin{eqnarray}\label{white_noise}
\langle\eta(t)\rangle=0\;, \quad
\langle\eta(t)\eta(t^{'})\rangle=\tau\delta(t-t^{'})\;,
\end{eqnarray}
and $\sigma$ is the amplitude of synaptic current noise. For
convenience we take $\tau$ as the unit of time in analytical
calculations.

\begin{figure}[!ht]
 \begin{center}
 \includegraphics[width=\columnwidth]{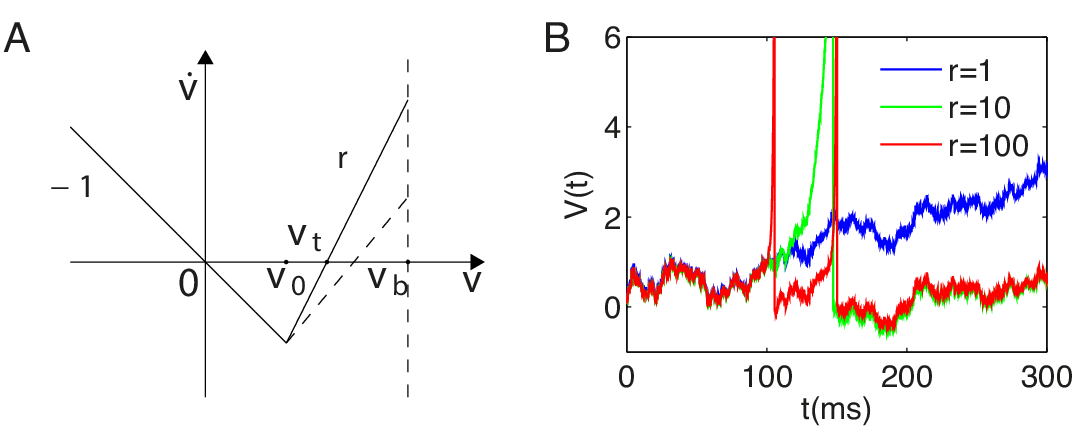}
\end{center}
 \caption{\label{fig_model}
{\bf Illustration of the $r-\tau$ model.}
 A, Illustration of the model. $v_0$ and $v_b$ are fixed, and $v_t\to v_0$ when $r$ goes to infinity.
 B, Membrane potential $V(t)$ trajectories for three different $r$.}
\end{figure}

As depicted in Fig. \ref{fig_model}A, the $r-\tau$ model exhibits both a
stable and an unstable fixed point.
%%%%%%%%%%%%%%%%%%%%%%%%%%%%%%%%%%%%%%%%%%%%%%
%%%%%%%%%%%%%%%%%%%%%%%%%%%%%%%%%%%%%%

The stable fixed point
represents the resting potential, while the unstable fixed point
represents the voltage threshold. $r$ is the AP onset rapidness and
$\tau/r$ sets the time scale of AP initiation. MP above the
voltage threshold will on average diverge exponentially $\sim e ^{rt/\tau}$.
A larger $r$ thus gives rise to a faster AP onset (Fig.
\ref{fig_model}B). The crossing point $v_0$ of the two MP ranges
sets the rheobase current $\mu_{th}$ and will be fixed, such that
$v_0=\mu_{th}=1$, in all results depicted. The threshold potential
$v_t$ is related to $v_0$ by $v_t=(1+1/r)v_0$. The threshold $v_t$ approaches $v_0$ when $r$ increases. 
When the MP reaches an absorbing boundary at $v_b$, it is reset to a resetting potential
$v_r$ after a refractory time $\tau_r^{'}$. When $\sigma=0$, the
neuron fires a periodic sequence of spikes when $\mu>\mu_{th}$, with
a firing rate $\nu_{0,tonic}$ given by
\begin{eqnarray}
\nu_{0,tonic}^{-1}&=& \ln
\frac{\mu-v_r}{\mu-v_0}+\frac{1}{r}\ln
\frac{r(v_b-v_t)+\mu}{\mu-v_0}+\tau_r^{'}\;.
\end{eqnarray}

The Fokker-Planck equation (FPE) corresponding to Eq. (\ref{lag1})
has the following form \cite{Risken}
\begin{widetext}
\begin{eqnarray}\label{fpe1}
&&\partial_t{P_1}(v,t)
+\partial_v(-v+\mu-D\partial_v)P_1(v,t)=0\;,\qquad -\infty<v \le v_0\nonumber\\
&&\partial_t{P_2}(v,t)+\partial_v(r(v-v_t)+\mu-D\partial_v)P_2(v,t)=0
\;,\; v_0<v\le v_b
\end{eqnarray}
\end{widetext}
where $D=\frac{1}{2} \sigma^2$ is the diffusion constant, and $P_{1,2}(v,t)$
denotes the probability density $P(v,t)$ of the MP in the ranges
$-\infty<v\le v_0$ and $v_0<v\le v_b$, respectively.

Defining the probability currents $J(v,t)$ by
\begin{eqnarray}\label{prob_current}
J_1(v,t)&=&(-v+\mu-D\partial_v)P_1(v,t)\;,\nonumber\\
J_2(v,t)&=&(r(v-v_{t})+\mu-D\partial_v)P_2(v,t)\;,
\end{eqnarray}
for the two MP ranges respectively, the FPE then becomes the equation for probability conservation,
\begin{eqnarray}
\partial_tP(v,t)+\partial_vJ(v,t)=0\;.
\end{eqnarray}

At the absorbing boundary $v_b$,
\begin{equation}\label{Pvb}
P_2(v_b,t)=0\;.
\end{equation}
The MP will be reset to $v_r$ after it reaches $v_b$ with a
refractory time $\tau_r^{'}$. The probability current at the
resetting point $v_r$ is therefore discontinuous, increased by a
finite step of size $J_2(v_b,t)$,
\begin{eqnarray}\label{current-jump}
J_1(v_r^+,t)-J_1(v_r^-,t)=J_2(v_b,t-\tau_r^{'})\;.
\end{eqnarray}
Since the probability density should be continuous at $v_r$,
\begin{equation}
P_1(v_r^+,t)-P_1(v_r^-,t)=0\;,
\end{equation}
Eq. (\ref{current-jump}) then corresponds to
\begin{equation}
\partial_v P_1(v_r^+,t)-\partial_v P_1(v_r^-,t)=\partial_v P_2(v_b,t-\tau_r^{'})\;.
\end{equation}
In addition the probability density and the probability current should
be continuous at $v_0$, which imply
\begin{eqnarray}
P_1(v_0,t)&=&P_2(v_0,t)\;,\nonumber\\
\partial_v P_1(v_0,t)&=&\partial_v P_2(v_0,t)\;.
\end{eqnarray}
Finally the normalization condition of the probability density
requires that
\begin{eqnarray}\label{Pinfty}
\lim_{v\to -\infty}P_1(v,t)=0\;.
\end{eqnarray}
With these boundary conditions the asymptotic part of the solution
of the FPE (\ref{fpe1}) is uniquely determined, which is enough for
our purpose. Initial conditions will also be needed to determine
the transient part of the solution of the FPE.

The instantaneous firing
rate of the population is given by the probability current into
the absorbing boundary,
\begin{eqnarray}\label{nu_definition}
\nu(t)\equiv J(v_b,t)=-D\partial_v P(v_b,t)\;.
\end{eqnarray}
This can be seen by considering the number of spikes fired in a
population of $N$ neurons in a short time interval $\delta t$. When
$\delta t$ is small, each neuron fires at most 1 spike and the
fraction of firing neurons is $J(v_b,t)\delta t$. There are $N
J(v_b,t)\delta t$ spikes fired within the population, which
demonstrates that $J(v_b,t)$ is the population firing rate. This
corresponds to define the time when the MP reaches the absorbing
boundary as the spike time. We will first solve the model with this
assumption. However, the position of the absorbing boundary $v_b$
just represents an arbitrary truncation point of the AP upstroke and
therefore has no physiological meaning. As described in the
introduction, the mere presence of an absorbing boundary already
induces pronounced artifacts. We will find that with this naive
definition of the firing rate, dynamical response properties do
strongly depend on the precise position of this truncation point.
Further examination of the model will reveal that by a renormalization procedure 
for the spike times the boundary dependence in the linear response disappear 
and the boundary induced artifacts are eliminated.  First, however, we will present the solutions of
the basic stationary and time-dependent response properties of the
simple $r-\tau$ model.

\subsection*{Electrophysiology methods} All experimental procedures used in this study conformed to National Institutes of Health regulations. Experimental protocols were approved by the Institutional Animal Care and Use Committee of University of Connecticut, USA. In vitro intracellular recordings were made from layer 2/3 pyramidal neurons in slices of rat visual cortex (Wistar rats, P17-P30), as described in our prior work \cite{volgushev2000,Tatjana2011}. The solution used during the preparation of the slices and during the recordings contained (in mM) 125 NaCl, 2.5 KCl, 2 CaCl$_2$, 1 MgCl$_2$, 1.25 NaH$_2$PO$_4$, 25 NaHCO$_3$, 25 D-glucose and was bubbled with 95\% O$_2$ and 5\% CO$_2$. In experiments with reduced extracellular [Na$^+$], NaCl was partially substituted by choline chloride, so that [Na$^+$] in the final solution was 56.25 mM, as compared to 151.25 mM in control extracellular solution. Whole-cell recordings were made with the patch electrodes (4-6 M½) filled with K-gluconate based solution (in mM: 130 K-Gluconate, 20 KCl, 4 Mg-ATP, 0.3 Na$_2$-GTP, 10 Na-Phosphocreatine, 10 HEPES) using the bridge mode of Axoclamp-2A (Axon Instruments, USA) or Dagan BVC-700A (Dagan Corporation, USA) amplifier. Data were digitized at 20kHz and stored in a computer for further processing. Current for injection into neurons was composed of (i) fluctuating component $\sigma_{noise}\eta(t)I(t)$, where $\eta(t)$ is an Ornstein-Uhlenbeck process with zero mean, unit variance and correlation time $\tau_{noise}=5$ ms, and $\sigma_{noise}$ is the standard deviation; (ii) small current steps (20 pA) and (iii) a DC component added if necessary to maintain desired firing rate of $\sim$3-6 Hz. Membrane potential fluctuations produced by the injected current were similar to those recorded in neocortical neurons in vivo \cite{destexhe2003,volgushev2006,azouz2000}.

%%%%%%%%%%%%%%%%%%%%%%%%%%%%%%%%%%
\section*{Results}
%%%%%%%%%%%%%%%%%%%%%%%%%%%%%%%%%%%
%%%%%%%%%%%%%%%%%%%
\subsection*{Stationary firing rate}
\begin{figure}[!ht]
 \centering
 \includegraphics[width=\columnwidth]{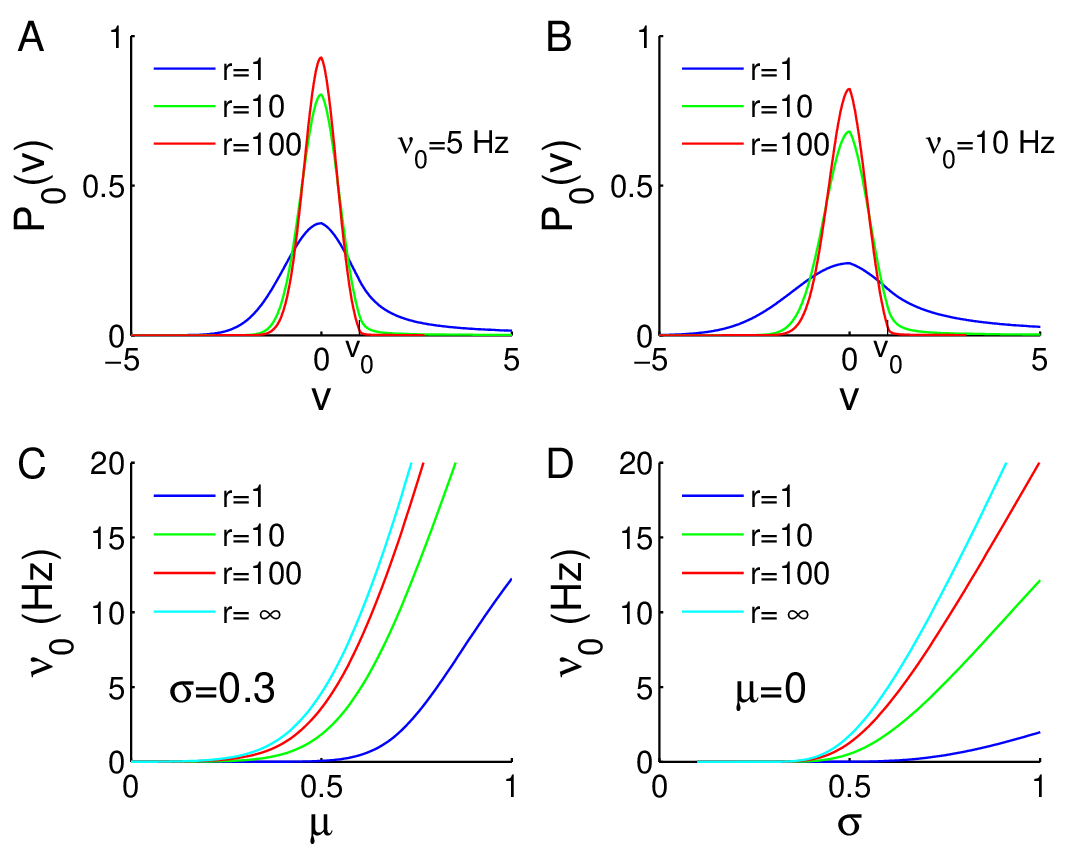}
 \caption{\label{fig_dens}
{ \bf Stationary probability density and firing rate.}
 A and B, Stationary probability density with firing rate
 5 Hz and 10 Hz, respectively. C and D, Dependence of the stationary firing rate on the mean input
 current and the noise strength in the noise driven regime, respectively. Parameters used here and in other figures:
$\tau_m=10\;\textrm{ms}$, $\mu=0$, $v_r=0$, $\tau_r=0$ and
$v_{b}=10$ if not denoted otherwise.}
\end{figure}

%%%%%%%%%%%%%%%%%%%
When the mean input current $\mu$ and noise amplitude $\sigma$ are constants, Eqs.
(\ref{fpe1}) are homogeneous and possess a stationary solution with
a constant probability current, $J(v,t)=\nu_0$, where $\nu_0$
is the stationary firing rate. We denote the stationary probability
density $P_0(v)$ as $P_{01}(v)$ and $P_{02}(v)$ for the two MP
ranges respectively, which are the stationary solutions of Eqs. (\ref{fpe1}).
Utilizing the boundary conditions Eq.
(\ref{Pvb}-\ref{Pinfty}) , we obtain
\begin{widetext}
\begin{eqnarray}\label{p0_vb}
P_{01}(v)&=&\frac{\nu_0}{\sigma}\;e^{-\frac{1}{\sigma^2}(v-\mu)^2}\;\bigg(2\int_{\frac{max(v,v_r)-\mu}{\sigma}}^{\frac{v_0-\mu}{\sigma}}\;
e^{y^2}dy
+\sqrt{\frac{\pi}{r}}e^{(1+\frac{1}{r})\frac{1}{\sigma^2}(v_0-\mu)^2}
\bigg(\textrm{Erfc}\bigg(\frac{\mu-v_0}{\sqrt{r}\sigma}\bigg)
-\textrm{Erfc}\bigg(\frac{\mu+r(v_b-v_t)}{\sqrt{r}\sigma}\bigg)\bigg)\bigg)\;,\nonumber\\
P_{02}(v)&=&\frac{\nu_0}{\sigma}\sqrt{\frac{\pi}{r}}\;e^{\frac{1}{r\sigma^2}(\mu+r(v-v_{t}))^2}
\bigg(\textrm{Erfc}\bigg(\frac{\mu+r(v-v_{t})}{\sqrt{r}\sigma}\bigg)
-\textrm{Erfc}\bigg(\frac{\mu+r(v_b-v_t)}{\sqrt{r}\sigma}\bigg)\bigg)\;.
\end{eqnarray}
\end{widetext}
Fig. \ref{fig_dens} shows the probability density for different $r$.
For a larger $r$, the density becomes more concentrates around the
resting potential (Fig. \ref{fig_dens}A). Increasing the stationary
firing rate increases the probability of finding the membrane
potential above the threshold (Fig. \ref{fig_dens}B).

%%%%%%%%%%%%%%%%%%%%%%%%%%%%%%%%%%%%%%%%%%%%%%%%%
%%%%%%%%%%%%%%%%%%%%%%%%%%%%%%%%%%%%%%%%%%%%%%%%

Note that at
the absorbing boundary $v_b$, there are $P_{02}(v_b)=0$ and
$P_{02}^{'}(v_b)=-\frac{\nu_0}{D}$. For $r\to\infty$, it is easy to
verify that $P_{01}(v_0)\to 0$ and $P_{01}^{'}(v_0)\to
-\frac{\nu_0}{D}$, i.e., the absorbing boundary is effectively
shifted back to $v_0$. 

The probability density function satisfies the following 
normalization condition,
\begin{eqnarray}
\int_{-\infty}^{v_b}P_0(v)\;dv+\nu_0 \tau_r^{'}=1\;,
\end{eqnarray}
from which the stationary firing rate $\nu_0$ is given by
\begin{widetext}
\begin{eqnarray}\label{nu0_vb}
\nu_0^{-1}&=&
\sqrt{\pi}\int_{(\mu-v_0)/\sigma}^{(\mu-v_r)/\sigma}\;dxe^{x^2}\textrm{Erfc}(x)\nonumber\\
&&+\frac{\pi}{2\sqrt{r}}\;e^{(1+\frac{1}{r})\frac{1}{\sigma^2}(v_0-\mu)^2}
\textrm{Erfc}\bigg(\frac{\mu-v_0}{\sigma}\bigg) \bigg(\textrm{Erfc}\bigg(\frac{\mu-v_0}{\sqrt{r}\sigma}\bigg)-\textrm{Erfc}\bigg(\frac{\mu+r(v_b-v_t)}{\sqrt{r}\sigma}\bigg)\bigg)\nonumber\\
&&+\frac{\sqrt{\pi}}{r}\int_{(\mu-v_0)/(\sqrt{r}\sigma)}^{(\mu+r(v_b-v_t))/(\sqrt{r}\sigma)}\;dx
e^{x^2}\bigg(\textrm{Erfc}(x)-\textrm{Erfc}\bigg(\frac{\mu+r(v_b-v_t)}{\sqrt{r}\sigma}\bigg)\bigg)+\tau_r^{'}\;.
\end{eqnarray}
\end{widetext}
Fig. \ref{fig_dens}C, D show the dependence of $\nu_0$ for different
$r$ on the mean current $\mu$ and noise level $\sigma$ respectively.
When $r$ is large, the dependence of the firing rate on $r$ becomes
weak. In the $r\to\infty$ limit, the second and third terms in Eq.
(\ref{nu0_vb}) approach zero, while the first term converges to the
stationary firing rate for the LIF model with the threshold at $v_0$
\cite{Tuckwell}.

We define the dimensionless density function
$\tilde{P}_{0}(v)$, such that
\begin{eqnarray}
P_{0}=\frac{\nu_0}{\sqrt{D}}\tilde{P}_{0}(v)\;.
\end{eqnarray}
The values of the dimensionless density and its derivative at $v_0$ will be needed
later,
\begin{eqnarray}
\tilde{P}_{0}(v_0)&=&\sqrt{\frac{\pi}{2r}}\;e^{\frac{1}{r\sigma^2}(v_0-\mu)^2}
\textrm{Erfc}\bigg(-\frac{v_0-\mu}{\sqrt{r}\sigma}\bigg)\;,\nonumber\\
\tilde{P}_{0}^{'}(v_0)&=&-\frac{1}{\sqrt{D}}\bigg(1+\frac{v_0-\mu}{\sqrt{D}}\tilde{P}_{0}(v_0)\bigg)\;.
\end{eqnarray}

In a noise-driven regime, cortical neurons  are driven to
spike mainly by synaptic noise. In this regime, a low rate limit therefore
corresponds to a weak noise limit, for which the Kramers rate
approximation can be applied \cite{Kramers}. The deterministic terms
in the right side of Eq. (\ref{lag1}) can be written as a negative
derivative of a potential $F(v)$, with
\begin{widetext}
\begin{eqnarray}
F(v)&=&\left\{ \begin{aligned} &\frac{1}{2}(v-\mu)^2\;,\qquad -\infty<v \le v_0\\
&-\frac{1}{2r}(r(v-v_t)+\mu)^2+\frac{1}{2}(1+\frac{1}{r})(v_0-\mu)^2
\;,\; v_0<v\le v_b
\end{aligned}
\right.
\end{eqnarray}
\end{widetext}
where the constant term is determined by the continuity of the potential at $v_0$. The Kramers rate is then given by \cite{Hanggi}
\begin{eqnarray}\label{kra1}
\nu_0^{Kramers}=\frac{\sqrt{-F^{''}(0)F^{''}(v_t)}}{2\pi}\;e^{-\Delta
F/D}\;,
\end{eqnarray}
where primes represent derivatives with respect to $v$ and $\Delta
F\equiv F(v_t)-F(0)$ is the potential difference between the unstable
fixed point and the stable fixed point. We obtain
\begin{eqnarray}
\nu_0^{Kramers}=\frac{\sqrt{r}}{2\pi}\;e^{-(1+\frac{1}{r})\frac{v_0(v_0-2\mu)}{\sigma^2}}\;.
\end{eqnarray}

\begin{figure}[!ht]
\begin{center}
\includegraphics[width=\columnwidth]{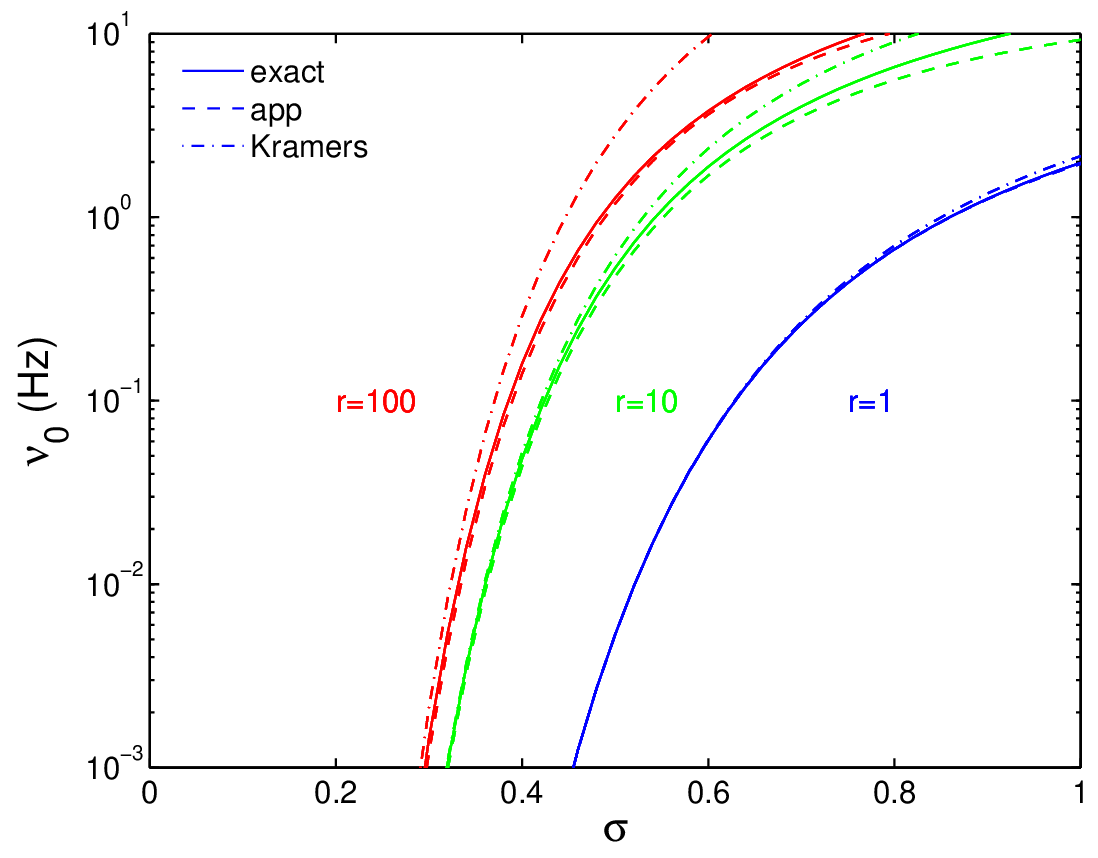}
\end{center}
\caption{\label{fig_nu0app}
{\bf Stationary firing rate and its approximation.}
Comparison of the stationary firing rate $\nu_0$ with its
approximation Eq. (\ref{nu0app}) (labeled as 'app') and the Kramers
rate for different $r$. }
\end{figure}

For a small $\sigma$, a simple approximate form can be found for the
stationary firing rate in the noise-driven regime,
\begin{eqnarray}\label{nu0app}
\nu_0^{-1}\simeq \frac{\sqrt{\pi}\sigma}{v_0-\mu}\;
e^{\frac{(v_0-\mu)^2}{\sigma^2}}+\frac{2\pi}{\sqrt{r}}\;e^{(1+\frac{1}{r})\frac{(v_0-\mu)^2}{\sigma^2}}\;.
\end{eqnarray}
In deriving Eq. (\ref{nu0app}) from Eq. (\ref{nu0_vb}), we have
replaced the complementary Error functions that is not approaching zero for small $\sigma$ with 2, and applied a partial integration for the
first term	 and keeping only
the leading term. The second term in Eq. (\ref{nu0app}) corresponds to
the Kramers rate Eq. (\ref{kra1}). In fact the difference between them disappears when we take into account the condition $\mu\ll \sigma$ that defines the noise-driven regime.  When $r$ is large,  the first
term dominates and gives the Kramers rate for a corresponding LIF
model with the threshold at $v_0$. Eq. (\ref{nu0app}) provides a
good approximation when the firing rate is low and is better than
the pure Kramers rate, as can seen from Fig. \ref{fig_nu0app}. The
approximation is better for small and large $r$ than for medium $r$.
%%%%%%%%%%%%%%%%%%%%%%%%%%%%%%%%%%%%%%%%%%%%%%%%%%%%%%%%
%%%%%%%%%%%%%%%%%%%%%%%%%%%%%%%%%%%%%%%%%%%%%%%%%%%%%%

%%%%%%%%%%%%%%%%%%%%%%%%%%%%%%%%
\subsection*{Firing rate dynamics for time dependent inputs}
%%%%%%%%%%%%%%%%%%%%%%%%%%%%%%%%
In the $r-\tau$ model the linear response can be solved
analytically. The solutions are conveniently expressed in terms of
the following parabolic cylinder functions: \small
\begin{eqnarray}
\psi_1(v)&=&U\bigg(-i\omega-\frac{1}{2},-\frac{v-\mu}{\sqrt{D}}\bigg),\nonumber\\
\psi_2(v)&=&U\bigg(-\frac{i\omega}{r}+\frac{1}{2},-\frac{r(v-v_{t})+\mu}{\sqrt{rD}}\bigg),\nonumber\\
\Phi_1(v)&=&U\bigg(-i\omega+\frac{1}{2},-\frac{v-\mu}{\sqrt{D}}\bigg),\nonumber\\
  \Phi_2(v)&=&U\bigg(-\frac{i\omega}{r}-\frac{1}{2},-\frac{r(v-v_{t})+\mu}{\sqrt{rD}}\bigg),\nonumber\\
\Upsilon_1(v)&=&U\bigg(-i\omega+\frac{3}{2},-\frac{v-\mu}{\sqrt{D}}\bigg),\nonumber\\
  \Upsilon_2(v)&=&U\bigg(-\frac{i\omega}{r}-\frac{3}{2},-\frac{r(v-v_{t})+\mu}{\sqrt{rD}}\bigg)\;,\nonumber\\
\psi_3(v)&=&\sqrt{\frac{\pi D}{2r}}V\bigg(-\frac{i\omega}{r}+\frac{1}{2},-\frac{r(v-v_{t})+\mu}{\sqrt{rD}}\bigg),\nonumber\\
\Phi_3(v)&=&\sqrt{\frac{\pi D}{2r}}V\bigg(-\frac{i\omega}{r}-\frac{1}{2},-\frac{r(v-v_{t})+\mu}{\sqrt{rD}}\bigg),\nonumber\\
\Upsilon_3(v)&=&\sqrt{\frac{\pi D}{2
r}}V\bigg(-\frac{i\omega}{r}-\frac{3}{2},-\frac{r(v-v_{t})+\mu}{\sqrt{rD}}\bigg).
\end{eqnarray}
\normalsize
$U(a,x)$ and $V(a,x)$ are two independent solutions of
Weber's equation \cite{abramowitz}. Some combinations of the
parabolic cylinder functions are helpful to simplify the
expressions:
\begin{eqnarray}
Y_1(v)&=&\psi_2(v)\psi_3(v_b)-\psi_2(v_b)\psi_3(v)\;,\nonumber\\
Y_2(v)&=&\psi_3(v)\Phi_2(v_b)-\frac{i\omega}{r}\psi_2(v)\Phi_3(v_b)\;,\nonumber\\
Y_3(v)&=&\psi_3(v)\Upsilon_2(v_b)-\frac{i\omega}{r}\bigg(1+\frac{i\omega}{r}\bigg)\psi_2(v)\Upsilon_3(v_b).
\end{eqnarray}
Note that $Y_1(v)$ satisfies $Y_1(v_b)=0$ and $Y_1^{'}(v_b)=1$. In
the following, any prime on a function represents derivative with
respect to $v$, and the arguments of functions are taken at $v_0$ if
not explicitly denoted otherwise.

%%%%%%%%%%%%%%%%%%%%%%%%%%%%%%%%%%%%%%%%%%%%%%%%
\subsubsection*{Firing rate response to a time dependent mean input current}
%%%%%%%%%%%%%%%%%%%%%%%%%%%%%%%%%%%%%%%%%%%%%%%%
To obtain the linear response of the $r-\tau$ model to mean current coded signals in the Fourier
domain, we choose $\mu(t)=\mu+\varepsilon \cos(\omega t)$. The instantaneous firing rate can then be
written as $\nu(t)=\nu_0+\varepsilon
|\nu_{1c}(\omega)|\textrm{cos}(\omega t -\phi_c(\omega))$ when
$\varepsilon$ is small. Here $|\nu_{1c}(\omega)|$ is the
transmission function and $\phi_c(\omega)$ is the phase lag, both of
which are functions of the signal frequency $\omega$.

The probability densities can be expanded in the modulation strength $\varepsilon$ as
\begin{eqnarray}\label{P1expan}
P_1(v,t)&=&P_{01}(v)+\varepsilon P_{11}(v,t)+\cdots\;,\nonumber\\
P_2(v,t)&=&P_{02}(v)+\varepsilon P_{12}(v,t)+\cdots\;,
\end{eqnarray}
where ``$\cdots$'' represents higher order terms in $\varepsilon$.
Here $P_{01}(v)$ and $P_{02}(v)$ are the stationary probability
densities, and $P_{11}(v,t)$ and $P_{12}(v,t)$ are the leading order
terms of the time dependent probability densities. At the linear
order in $\varepsilon$, the FPE is then given by
\begin{widetext}
\begin{eqnarray}
\partial_t{P_{11}}(v,t)&=&\partial_v(v-\mu+D\partial_v)P_{11}(v,t)-\cos(\omega
t)P_{01}^{'}(v)\;,\qquad\quad\quad -\infty<v\leq v_0\nonumber\\
\partial_t{P_{12}}(v,t)&=&\partial_v(-rv+rv_t-\mu+D\partial_v)P_{12}(v,t)-
\cos(\omega t)P_{02}^{'}(v) \;, \quad v_0<v\leq v_b
\end{eqnarray}
\end{widetext}
Factoring $P_{11}$ and $P_{12}$ as follows
\begin{widetext}
\begin{eqnarray}\label{P1fac}
P_{11}(v,t)&=&\frac{1}{2}\big(e^{-i\omega
t}q_1(v,\omega)+e^{i\omega t}\bar{q}_1(v,\omega)\big)\;e^{-(v-\mu)^2/4D}\;,\nonumber\\
P_{12}(v,t)&=&\frac{1}{2}\big(e^{-i\omega t}q_2(v,\omega)+e^{i\omega
t}\bar{q}_2(v,\omega)\big)\;e^{(rv^2-2(rv_t-\mu)v)/4D}\;,
\end{eqnarray}
\end{widetext}
where $\bar{q}_{1,2}(v,\omega)$ represent complex conjugates of
$q_{1,2}(v,\omega)$, we obtain

\begin{widetext}
\begin{eqnarray}\label{q12}
&&Dq_1^{''}(v,\omega)-\bigg(\frac{(v-\mu)^2}{4D}-\frac{1}{2}-i\omega\bigg)q_1(v,\omega)=e^{(v-\mu)^2/4D}
P_{01}^{'}(v)\;,\nonumber\\
&&\frac{D}{r}q_2^{''}(v,\omega)-\bigg(\frac{(
v-v_t+\mu/r)^2}{4D/r}+\frac{1}{2}-\frac{i\omega}{r}\bigg)q_2(v,\omega)=\frac{1}{r}e^{-(rv^2-2(rv_t-\mu)v)/4D}
P_{02}^{'}(v)\;.
\end{eqnarray}
\end{widetext}
Substituting Eq. (\ref{P1expan}) and Eq. (\ref{P1fac}) into the
boundary conditions Eqs. (\ref{Pvb}-\ref{Pinfty}), we see that
$q_{1,2}(v,\omega)$ satisfy the following boundary conditions,
\begin{eqnarray}
\lim_{v\to-\infty} q_1(v,\omega)&=& 0\;,\label{q1infty}\\
q_2(v_b,\omega)&=&0\;,\label{q1vb}\\
q_1(v_0,\omega)&=&q_2(v_0,\omega)e^{\Delta_{02}}\;,\label{q1v01}\\
q_1^{'}(v_0,\omega)&=&q_2^{'}(v_0,\omega)e^{\Delta_{02}}\;,\label{q1v02}\\
q_1^{'}(v_r^+,\omega)-q_1^{'}(v_r^-,\omega)&=&q_2^{'}(v_b,\omega)
e^{\Delta_{01}+i\omega\tau_r^{'}}\;,\label{q1vr}
\end{eqnarray}
where
\begin{eqnarray}
\Delta_{01}\equiv ((v_r-\mu)^2+(rv_b^2-2(rv_t-\mu)v_b))/4D\;,\nonumber\\
\Delta_{02}\equiv ((v_0-\mu)^2+(rv_0^2-2(rv_t-\mu)v_0))/4D\;.
\end{eqnarray}
The calculation of $q_{1,2}(v)$ here and in the noise coded signal
case can be performed through a Green's function approach. Details of
calculations are presented in the supplementary material.

Till linear order in $\varepsilon$, the instantaneous firing rate is given by
\begin{widetext}
\begin{eqnarray}
\nu(t)&=&-D\partial_v P(v_b,t)\nonumber\\
&=&\nu_0-\frac{\varepsilon}{2} D \big (e^{-i\omega
t}q_2^{'}(v_b,\omega)+e^{i\omega t}\bar{q}_2^{'}(v_b,\omega)\big)e^{(rv_b^2-2(rv_t-\mu)v_b)/4D}\nonumber\\
&=&\nu_0+\varepsilon |\nu_{1c}(\omega)|\cos(\omega t
-\phi_c(\omega))\;,
\end{eqnarray}
\end{widetext}
where
\begin{eqnarray}
\nu_{1c}(\omega)=-Dq_2^{'}(v_b,\omega)e^{(rv_b^2-2(rv_t-\mu)v_b)/4D}
\end{eqnarray}
is the response function. The absolute value of
$\nu_{1c}(\omega)$ is the transmission function, while its phase
angle gives the phase lag $\phi_c(\omega)$ of the linear response, $\phi_c(\omega)=\arg(\nu_{1c}(\omega))$.

Interestingly, we find that $\nu_{1c}(\omega)$ can be
decomposed into two parts,
\begin{eqnarray}\label{nu1c_decomp}
\nu_{1c}(\omega)=\nu_{1c}^{Low}(\omega)+\nu_{1c}^{High}(\omega)\;,
\end{eqnarray}
that each dominates the low and high frequency behavior respectively. In Eq. (\ref{nu1c_decomp}),
\begin{widetext}
\begin{eqnarray}\label{nu1clow}
\nu_{1c}^{Low}(\omega)=\frac{\nu_0}{\sqrt{D}}
\frac{i\omega}{(1-i\omega)(1+i\omega/r)}
\frac{(1+1/r)(\psi_1\tilde{P}_{01}-\sqrt{D}\Phi_1\tilde{P}_{01}^{'})-
(1+i\omega/r)\Phi_1(v_r)e^{\Delta_0}}{
\psi_1(v_r)e^{\Delta_0+i\omega\tau_r^{'}}+(Y_1\psi_1^{'}-Y_1^{'}\psi_1)e^{\Delta_1}}\;,
\end{eqnarray}
\end{widetext}
and
\begin{widetext}
\begin{eqnarray}\label{nu1chigh}
\nu_{1c}^{High}(\omega)&=&\frac{\nu_0}{\sqrt{r D}}
\frac{1}{1+i\omega/r}\frac{(Y_{2}\psi_1^{'}-Y_{2}^{'}\psi_1)e^{\Delta_1}}{
\psi_1(v_r)e^{\Delta_0+i\omega\tau_r^{'}}+(Y_1\psi_1^{'}-Y_1^{'}\psi_1)e^{\Delta_1}}\;,
\end{eqnarray}
\end{widetext}
where
\begin{eqnarray}\label{delta01}
\Delta_0 &\equiv & ((v_r-\mu)^2-(v_0-\mu)^2)/4D\nonumber\\
&=&(v_0-v_r)(2\mu-v_0-v_r)/4D\;,\nonumber\\
\Delta_1 &\equiv &
((rv_0^2-2(rv_t-\mu)v_0)-(rv_b^2-2(rv_t-\mu)v_b))/4D\nonumber\\
&=&(v_0-v_b)(2\mu-v_0+r(v_b-vt))/4D\;.
\end{eqnarray}
The constants $\Delta_0$ and $\Delta_1$ have a simple interpretation
in the Kramers approximation of the model. They measure the
potential differences between $v_r$ and $v_0$ or $v_0$ and $v_b$ in
unit of the diffusion constant $D$ respectively.
%Note that a typo existed in \cite{wei_wolf2012}: there is no $i\omega \tau_r$ in the nominator of all the
%expressions for $\nu_1$.
%%%%%%%%%%%%%%%%%%%%%%%%%%%%%%%%%%%%%%%%%%%%%%%%%%%%%%%%%%%%%%%
\subsubsection*{Firing rate response to a time dependent noise level}
\begin{figure}[!ht]
  \centering
  \includegraphics[width=\columnwidth]{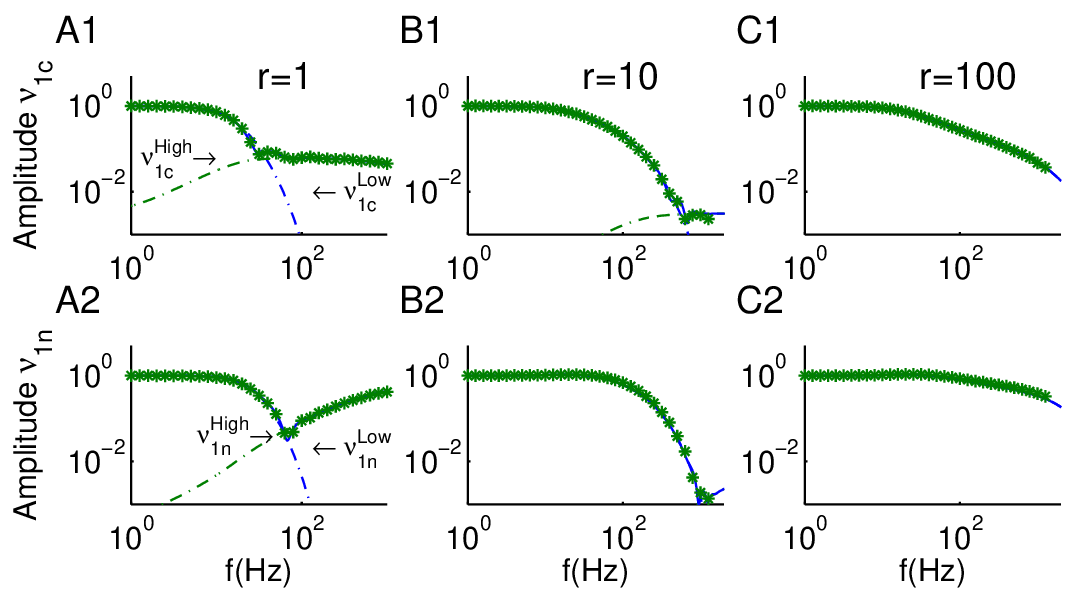}
  \caption{\label{fig_nu1}
{\bf Normalized transmission functions
$\nu_{1}(\omega)/\nu_{1}(0.1)$ for different $r$.} A1, B1 and C1 for current coded
  signals with $r=1, 10, 100$, respectively;  A2, B2 and C2 for noise coded
  signals with $r=1, 10, 100$, respectively. $\nu_0=5\;\textrm{Hz}$. 
  The dashed and solid lines are theoretical results, and the asterisks are results from numerical
  simulation.}
\end{figure}

%%%%%%%%%%%%%%%%%%%%%%%%%%%%%%%%%%%%%%%%%%%%%%%%%%%%%%%%%%%%%%%
For noise coded signals,  we choose
$\sigma(t)=\sigma+\varepsilon\textrm{cos}(\omega t)$. Analogous to the
case of mean modulation, the probability densities can be expanded in $\varepsilon$ as
\begin{eqnarray}\label{ch2-P1-factor}
P_1(v,t)&=&P_{01}(v)+\varepsilon\sigma P_{21}(v,t)+\cdots\;,\nonumber\\
P_2(v,t)&=&P_{02}(v)+\varepsilon\sigma P_{22}(v,t)+\cdots\;,
\end{eqnarray}
and the FPE at linear order in $\varepsilon$ becomes
\begin{eqnarray}
\partial_t{P_{21}}(v,t)&=&\partial_v(v-\mu+D\partial_v)P_{21}(v,t)\nonumber\\
&&+\cos(\omega t)P_{01}^{''}(v)\;,\quad -\infty<v\le v_0\nonumber\\
\partial_t{P_{22}}(v,t)&=&\partial_v(-rv+rv_t-\mu+D\partial_v)P_{22}(v,t)\nonumber\\
&&+\cos(\omega
t)P_{02}^{''}(v)\;,\quad v_0<v<v_b
\end{eqnarray}
Factoring the densities as above,
\begin{widetext}
\begin{eqnarray}
P_{21}(v,t)&=&\frac{1}{2}\big(e^{-i\omega t}q_1(v,\omega)+e^{i\omega
t}\bar{q}_1(v,\omega)\big)e^{-(v-\mu)^2/4D}\;,\nonumber\\
P_{22}(v,t)&=&\frac{1}{2}\big(e^{-i\omega t}q_2(v,\omega)+e^{i\omega
t}\bar{q}_2(v,\omega)\big)e^{(rv^2-2(rv_t-\mu)v)/4D}\;,
\end{eqnarray}
\end{widetext}
we obtain the following equations
\begin{widetext}
\begin{eqnarray}\label{fpe-nu1n}
Dq_1^{''}(v,\omega)-\bigg(\frac{(v-\mu)^2}{4D}-\frac{1}{2}-i\omega\bigg)q_1(v,\omega)
&=&-e^{(v-\mu)^2/4D}P_{01}^{''}(v)\;,\nonumber\\
\frac{D}{r}q_2^{''}(v,\omega)-\bigg(\frac{(
v-v_t+\mu/r)^2}{4D/r}+\frac{1}{2}-\frac{i\omega}{r}\bigg)q_2(v,\omega)
&=&-\frac{1}{r}e^{-(rv^2-2(rv_t-\mu)v)/4D}P_{02}^{''}(v)\;.
\end{eqnarray}
\end{widetext}
The instantaneous firing rate is given by
\begin{eqnarray}
\nu(t)&=&-(D+\varepsilon\sigma \cos(\omega
t))\partial_v(P_{02}+\varepsilon\sigma P_{22})|_{v_b}\nonumber\\
&=&\nu_0+\varepsilon\sigma |\nu_{1n}(\omega)|\cos(\omega t
-\phi_n(\omega))\;,
\end{eqnarray}
where
\begin{eqnarray}\label{nu1nq}
\nu_{1n}(\omega)=\frac{\nu_0}{D}-Dq_2^{'}(v_b,\omega)e^{(rv_b^2-2(rv_t-\mu)v_b)/4D}
\end{eqnarray}
is the response function, 
and $\phi_n(\omega)= \arg(\nu_{1n}(\omega))$ is the phase lag. Again
$\nu_{1n}(\omega)$ can be decomposed into two parts,
\begin{eqnarray}\label{nu1n_decomp}
\nu_{1n}(\omega)&=&\nu_{1n}^{Low}(\omega)+\nu_{1n}^{High}(\omega)\;,
\end{eqnarray}
each dominating the low and high frequencies response respectively. In Eq. (\ref{nu1n_decomp}),
\begin{widetext}
\begin{eqnarray}\label{nu1nlow}
\nu_{1n}^{Low}(\omega)&=&\frac{\nu_0}{D}\frac{i\omega(i\omega-1)}{(2-i\omega)(2+i\omega/r)}\frac{(1+1/r)(\frac{i\omega}{1-i\omega} \phi_1
\tilde{P}_{01} +2\sqrt{D}\Upsilon \tilde{P}_{01}^{'})
+(2+i\omega/r)\Upsilon(v_r)e^{\Delta_0}}{
\psi_1(v_r)e^{\Delta_0+i\omega\tau_r^{'}}+(Y_1\psi_1^{'}-Y_1^{'}\psi_1)e^{\Delta_1}}\;,
\end{eqnarray}
\end{widetext}
and
\begin{widetext}
\begin{eqnarray}\label{nu1nhigh}
\nu_{1n}^{High}(\omega)&=&\frac{\nu_0}{D}\frac{1}{2+i\omega/r}
\frac{(Y_{3}\psi_1^{'}-Y_{3}^{'}\psi_1)e^{\Delta_1}}{
\psi_1(v_r)e^{\Delta_0+i\omega\tau_r^{'}}+(Y_1\psi_1^{'}-Y_1^{'}\psi_1)e^{\Delta_1}}\;.
\end{eqnarray}
\end{widetext}
Fig. \ref{fig_nu1} illustrates that
$\nu_{1}^{Low}(\omega)$ dominate for the low and intermediate
frequency range, while the $\nu_{1}^{High}(\omega)$ parts are
responsible for the high frequency limit. Note that the frequency
$f$ is related to the angular frequency $\omega$ here by
$\omega=2\pi f$. Here and in the following, both cases are referred
to when the subscript $``c"$ or $``n"$ is dropped. As we will see, the
$\nu_{1}^{High}(\omega)$ parts reflect mainly artifacts from the
absorbing boundary condition. It is the $\nu_{1}^{Low}(\omega)$ parts
which are biophysically relevant and reflect the influence of AP
onset dynamics on the dynamical response.

%%%%%%%%%%%%%%%%%%%%%%%%%%%%%%%%%%%%%%%%%%
%%%%%%%%%%%%%%%%%%%%%%%%%%%%%%%%%%%%%%%%%%%%%

%%%%%%%%%%%%%%%%%%%%%%%%%%%%%%%%%%%%%%%%%%%%%%%%
\subsection*{Relation to the LIF model}
%%%%%%%%%%%%%%%%%%%%%%%%%%%%%%%%%%%%%%%%%%%%%%%%
%%%%%%%%%%%%%%%%%%%%%%%%%%%%%%%%%
\subsubsection*{Large $r$ limit}
%%%%%%%%%%%%%%%%%%%%%%%%%%%%%%%%%
In the large $r$ limit, one expects that the $r-\tau$ model exhibits
the same dynamics as the LIF model and that the voltage threshold is
effectively shifted back to $v_0$. We have seen that the stationary
firing rate reduces to that for the LIF model when $r\to\infty$. In
the following we verify directly that for linear response this also
holds: the $\nu_{1}^{Low}(\omega)$ parts of the linear response give
exactly the result of the LIF model, while the
$\nu_{1}^{High}(\omega)$ parts approach zero when $r\to\infty$. First note that when
$r\to \infty$, the probability density $P_{01}(v_0)\to 0$ and
$P_{01}^{'}(v_0)\to -\frac{\nu_0}{D}$. For fixed values of $\omega$, 
arguments of some parabolic cylinder functions, e.g., $\psi_2(v_0)$ and
$\psi_2(v_b)$ in $Y_2(v_0)$, approach zero or minus
infinity in the $r\to \infty$ limit. By applying the
corresponding limiting expressions in the supplementary material, we
find in particular that
\begin{eqnarray}
&&Y_1(v_0)e^{\Delta_1}\to 0\;,\quad Y_1^{'}(v_0)e^{\Delta_1}\to 1\;,\nonumber\\ &&Y_2(v_0)e^{\Delta_1}\to 0\;,\quad
Y_2^{'}(v_0)e^{\Delta_1}\to 0\;,\nonumber\\ &&Y_3(v_0)e^{\Delta_1}\to
0\;,\quad Y_3^{'}(v_0)e^{\Delta_1}\to 0\;,
\end{eqnarray}
in the large $r$ limit. Substituting these into the expressions for
$\nu_{1}(\omega)$, we find that in the large $r$ limit, the
$\nu_{1}^{High}(\omega)$ parts  become zero and the
$\nu_{1}^{Low}(\omega)$ parts give exactly the linear response of
the LIF model with the threshold at $v_0$ \cite{Lindner2001}. The high
frequency behaviors of the LIF model, $\nu_{1c}^{LIF}(\omega)\to
\frac{\nu_0}{\sqrt{D}}\frac{1}{\sqrt{\omega}}e^{i\pi/4}$ and
$\nu_{1n}^{LIF}(\omega)\to \frac{\nu_0}{D}$, are obtained in the
$r-\tau$ model by taking $\omega\to\infty$ after taking
$r\to\infty$, contributed by the $\nu_{1}^{Low}(\omega)$ parts. This
demonstrates that the $\nu_{1}^{Low}(\omega)$ parts are the biophysically
relevant parts of the linear response and the LIF model can be taken as having an infinite
AP onset rapidness at the threshold (see \cite{wei_wolf2012} for more discussion about this).
%%%%%%%%%%%%%%%%%%%%%%%%%%%%%%%%%
\subsubsection*{Large $\omega$ limit}
%%%%%%%%%%%%%%%%%%%%%%%%%%%%%%%%%
%The fact that the $\nu_{1}^{High}(\omega)$ parts in the linear
%response represent boundary induced artifacts is further supported
%by considering their high frequency limits. 
For finite $r$ and $v_b$, the high frequency limit of $\nu_{1}(\omega)$ can be
obtained by applying the large $\omega$ expansion, presented in the
supplementary material, to all the parabolic cylinder functions. For $\nu_{1}^{High}(\omega)$ parts, we
find
\begin{eqnarray}
&&\nu_{1c}^{High}(\omega)\to
\frac{\nu_0}{\sqrt{D}}\frac{1}{\sqrt{\omega}}e^{i\pi/4}\;,\nonumber\\
&&\nu_{1n}^{High}(\omega)\to \frac{\nu_0}{D}\;.
\end{eqnarray}
This is exactly the same high frequency behavior as found in the LIF
model \cite{Brunel2001,Lindner2001}. The
$\nu_{1}^{Low}(\omega)$ parts decay to zero exponentially when
$\omega\to\infty$ for a finite $r$. 

These results demonstrate that the
linear response of the $r-\tau$ model with a finite absorbing
boundary possesses the same high frequency limit as the LIF model
independent of the AP onset rapidness $r$. This feature originates
from the absorbing boundary condition assigned at the truncation
point of the AP waveform. For the LIF model, the high frequency
behavior in the linear response can be viewed as originating either
from the absorbing boundary or from an infinite fast initiation of
the APs.

%%%%%%%%%%%%%%%%%%%%%%%%%%%%%%%%%%%%
\subsection*{Spike time renormalization using a negative refractory time}
%%%%%%%%%%%%%%%%%%%%%%%%%%%%%%%%%%%%
In one dimensional neuron models, the spike time is usually taken at the time when the
MP reaches an absorbing boundary. For example, in
nonlinear IF models, like the QIF and EIF models, the spike time is usually taken at
infinite voltage. Note that spike times that are different from the time reaching $\pi$ in the 
Theta neuron model (corresponding to the boundary at infinity in the QIF model) was investigated, 
which has significant impact on the high frequency limit of the linear response \cite{Naundorf2005}.

In the $r-\tau$ model, we have taken the time $t_b$ when the MP reaches a
large but finite absorbing boundary $v_b$ as the spike time, since there is no finite
time blow-up here due to the linear spike generating current.  A more
natural choice of the spike time, however, is at some time point before $t_b$, and in an ideal
situation the dependence of the firing rate response on the boundary should be finally
eliminated completely since it is chosen arbitrarily and has no
physiological meaning. We will show that this can be realized by
performing a renormalization procedure for the spike time in which $v_b\to\infty$, and introducing a negative,
$v_b$ dependent counterterm in the bare refractory time $\tau_r^{'}$. This renormalization procedure can eliminate the $v_b$
dependence in both the stationary and linear responses of the $r-\tau$ model. Before proceeding, however, 
let us first show how the linear responses depend on $v_b$ when $v_b$ is large.

%%%%%%%%%%%%%%%%%%%%%%%%%
\subsubsection*{Large $v_b$ approximation for linear response}
%%%%%%%%%%%%%%%%%%%%%%%%%%%%%%%%%%%%%%%%%%%%
The expressions for the linear response are significantly simplified
and the dependence on $v_b$ becomes transparent when
$v_b\gg v_t$, in which case the large argument expansion of the parabolic cylinder
functions with argument at $v_b$ can be applied. First note that
for large $v_b$,
\begin{eqnarray}
Y_1(v_0)\;e^{\Delta_1}&\simeq&-\sqrt{\frac{D}{r}}\;\phi_{12}(v_0)\;e^{x_1^2/4-i\omega\Delta t}\;,
\end{eqnarray}
where $x_1=(\mu-v_0)/\sqrt{r D}$, and
\begin{eqnarray}\label{deltat}
\Delta t=\frac{1}{r}\ln\frac{\mu+r(v_b-v_t)}{\sqrt{r D}}\;.
\end{eqnarray}
$\phi_{12}(v)$ is a parabolic cylinder function which satisfies the same equation
as $\psi_2(v)$ and $\psi_3(v)$,
\begin{eqnarray}
\phi_{12}(v)\equiv
U\bigg(-i\omega/r+\frac{1}{2},\frac{r(v-v_t)+\mu}{\sqrt{r D}}\bigg)
\end{eqnarray}

Similarly, we have
\begin{eqnarray}\label{largevb}
Y_2(v_0)\;e^{\Delta_1}&\simeq&-\frac{D}{\mu+r(v_b-v_t)}\;\frac{i\omega}{r}\;\phi_{12}(v_0)\;e^{x_1^2/4-i\omega\Delta t}\;,\nonumber\\
Y_3(v_0)\;e^{\Delta_1}&\simeq&\frac{D\sqrt{rD}}{(\mu+r(v_b-v_t))^2}\;i\omega\big(1+\frac{i\omega}{r}\big)\;\phi_{12}(v_0)\;e^{x_1^2/4-i\omega\Delta t}\;.
\end{eqnarray}
The response functions then become
\begin{widetext}
\begin{eqnarray}
\nu_{1c}^{Low}(\omega)&\simeq&\frac{\nu_0}{\sqrt{D}}\frac{i\omega e^{i\omega \Delta t}}{(1-i\omega)(1+i\omega/r)}
\frac{(1+1/r)(\psi_1\tilde{P}_{01}-\sqrt{D}\Phi_1\tilde{P}^{'}_{01})-
(1+i\omega/r)\Phi_1(v_r)e^{\Delta_0}}{\psi_1(v_r)e^{\Delta_0+i\omega (\Delta t+\tau_r^{'})}-\sqrt{D/r}(\phi_{12}\psi_1^{'}-
\phi_{12}^{'}\psi_1)e^{x_1^2/4}}\;,\label{nu1clow-large-vb}\\
\nu_{1n}^{Low}(\omega)&\simeq&\frac{\nu_0}{D}\frac{i\omega(i\omega-1)e^{i\omega \Delta t}}{(2-i\omega)(2+i\omega/r)}
\frac{(1+1/r)(\frac{i\omega}{1-i\omega} \Phi_1 \tilde{P}_{01}
+2\sqrt{D}\Upsilon \tilde{P}_{01}^{'})
+(2+i\omega/r)\Upsilon(v_r)e^{\Delta_0}}
{\psi_1(v_r)e^{\Delta_0+i\omega (\Delta t+\tau_r^{'})}-\sqrt{D/r}(\phi_{12}\psi_1^{'}-
\phi_{12}^{'}\psi_1)e^{x_1^2/4}}\;,\label{nu1nlow-large-vb}
\end{eqnarray}
\end{widetext}
for the $\nu_{1}^{Low}(\omega)$ parts and
\begin{widetext}
\begin{eqnarray}\label{nu1high-large-vb}
\nu_{1c}^{High}(\omega)&\simeq&
\frac{\nu_0}{r(v_b-v_t)+\mu}\frac{-i\omega/r}{1+i\omega/r}
\frac{\sqrt{D/r}(\phi_{12}\psi_1^{'}-
\phi_{12}^{'}\psi_1)e^{x_1^2/4}}{\psi_1(v_r)e^{\Delta_0+i\omega (\Delta t+\tau_r^{'})}-\sqrt{D/r}(\phi_{12}\psi_1^{'}-
\phi_{12}^{'}\psi_1)e^{x_1^2/4}}\;,\\
\nu_{1n}^{High}(\omega)&\simeq&
\frac{\nu_0}{(r(v_b-v_t)+\mu)^2}\frac{i\omega(1+i\omega/r)}{2+i\omega/r}
\frac{\sqrt{D/r}(\phi_{12}\psi_1^{'}-
\phi_{12}^{'}\psi_1)e^{x_1^2/4}}{\psi_1(v_r)e^{\Delta_0+i\omega (\Delta t+\tau_r^{'})}-\sqrt{D/r}(\phi_{12}\psi_1^{'}-
\phi_{12}^{'}\psi_1)e^{x_1^2/4}}\;,
\end{eqnarray}
\end{widetext}
for the $\nu_{1}^{High}(\omega)$ parts.

\begin{figure}[tb]
 \begin{center}
 \includegraphics[width=\columnwidth]{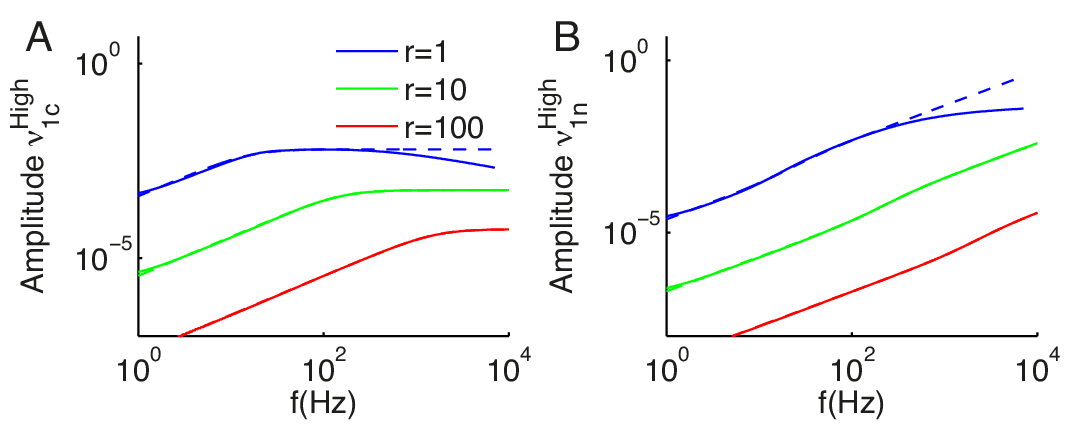}
 \end{center}
 \caption{ \label{fig_nu1highapp}
{\bf The $\nu_{1}^{High}(\omega)$ parts
in the linear response.} A, for current coded signals;  B, for
noise coded signals.  $\nu_0=5\;\textrm{Hz}$. The dashed lines are from
asymptotic approximation Eq. (\ref{nu1_vb}).
}
\end{figure}

The expressions for $\nu_{1}^{High}(\omega)$ can be further
simplified when $\omega$ is not very small ($\omega\geq 1$). In the denominator of $\nu_{1}^{High}(\omega)$, the
contribution from $\psi_1(v_r)$ term is negligible compared to the
other terms, which then implies
\begin{eqnarray}\label{nu1_vb}
\nu_{1c}^{High}(\omega)&\simeq&\frac{\nu_0}{r(v_b-v_t)+\mu}\frac{i\omega}{r+i\omega}\;,\nonumber\\
\nu_{1n}^{High}(\omega)&\simeq&-\frac{\nu_0}{(r(v_b-v_t)+\mu)^2}\frac{i\omega(1+i\omega/r)}{2+i\omega/r}\;.
\end{eqnarray}
From Fig. \ref{fig_nu1highapp} we see that the approximations
Eq. (\ref{nu1_vb}) agree well with the exact results, Eq.
(\ref{nu1chigh}) and (\ref{nu1nhigh}), except for very low and very
high frequencies.

%%%%%%%%%%%%%%%%%%%%%%%%%%%%%%%%%%%%%%%%%%%%%
%%%%%%%%%%%%%%%%%%%%%%%%%%%%%%%%%%%%%%%%%%%%%
In the expressions of $\nu_1$, the stationary firing rate $\nu_0$ also depends on $v_b$. When $v_b\to\infty$, $\nu_0$ is given by
\begin{widetext}
\begin{eqnarray}\label{nu0_renomalized}
\nu_0^{-1}&=&
\sqrt{\pi}\int_{(\mu-v_0)/\sigma}^{(\mu-v_r)/\sigma}\;dxe^{x^2}\textrm{Erfc}(x)+\frac{\pi}{2\sqrt{r}}e^{(1+\frac{1}{r})\frac{1}{\sigma^2}(v_0-\mu)^2}\textrm{Erfc}\bigg(\frac{\mu-v_0}{\sigma}\bigg)
\textrm{Erfc}\bigg(\frac{\mu-v_0}{\sqrt{r}\sigma}\bigg)\nonumber\\
&&+\lim_{v_b\to\infty}\bigg(\frac{\sqrt{\pi}}{r}\int_{(\mu-v_0)/(\sqrt{r}\sigma)}^{(\mu+r(v_b-v_{t})/(\sqrt{r}\sigma)}\;dx
e^{x^2}\textrm{Erfc}(x)\bigg)+\tau_r^{'}\;.
\end{eqnarray}
\end{widetext}
The integral in the second line is logarithmic divergent,  as can be seen by using the following asymptotic expansion of the complementary error function
\begin{eqnarray}\label{erfc_expansion}
\sqrt{\pi}e^{x^2}\textrm{Erfc}(x)\simeq \frac{1}{x}\;,\qquad \textrm{for}\; x\gg 1\;.
\end{eqnarray}
Therefore $\nu_0$ approaches zero in the large $v_b$ limit, due to the linear spike generating current in the $r-\tau$ model.

We see that in the response functions the $\nu_{1}^{Low}(\omega)$ parts show only weak
dependence on $v_b$, i.e., through a frequency dependent phase
$\exp(i\omega\Delta t)$ and that in $\nu_0$. Beside these there is no $v_b$ dependence in
$\nu_{1}^{Low}(\omega)$. The $\nu_{1}^{High}(\omega)$ parts, on the
contrary, are strongly dependent on $v_b$, with a suppression factor $\frac{1}{rv_b}$ for current coded signals and
$\frac{1}{r^2v_b^2}$ for noise coded signals when $v_b$ is large. Together with the large $r$ and large $\omega$ limit behaviors, this suggests that
the $\nu_{1}^{High}(\omega)$ parts represent artifacts from the
absorbing boundary, while the $\nu_{1}^{Low}(\omega)$ parts
constitute the biophysically meaningful parts of the linear response
of the model \cite{wei_wolf2012}. In spiking neuron models with boundaries at infinity, e.g., in the quadratic IF (QIF) model and exponential IF (EIF) model, the $v_b\to \infty$ limit is taken by default
and therefore the boundary induced artifacts are suppressed. In the
$r-\tau$ model, as will be shown in the following sections, we are still allowed to take
the $v_b\to \infty$ limit to suppress the artifacts by a renormalization of the spike time.

%%%%%%%%%%%%%%%%%%%%%%%%%%%%%%%%%%%%
\subsubsection*{Stationary response with spike time renormalization}
%%%%%%%%%%%%%%%%%%%%%%%%%%%%%%%%%%%%
Motived by the $v_b$ dependence of the linear response, we define $\tau_r^{'}=-\Delta t+\overline{\Delta t}+\tau_r$, where $\tau_r\ge 0$ is a finite renormalized refractory time and the counterterm $\Delta t$ is defined in Eq. (\ref{deltat}). $\overline{\Delta t}$ is a constant part of the refractory period. This definition of the bare and renormalized refractory times correspond to backshift the unrenormalized spike time $\Delta t-\overline{\Delta t}$ and frozen at the reset voltage $v_r$ for a duration $\tau_r$. The necessity of a constant term $\overline{\Delta t}$ will be discussed in the section for step response. The renormalized stationary firing rate becomes
\begin{widetext}
\begin{eqnarray}\label{nu0_renomalized}
\nu_0^{-1}&=&
\sqrt{\pi}\int_{(\mu-v_0)/\sigma}^{(\mu-v_r)/\sigma}\;dxe^{x^2}\textrm{Erfc}(x)+\frac{\pi}{2\sqrt{r}}e^{(1+\frac{1}{r})\frac{1}{\sigma^2}(v_0-\mu)^2}\textrm{Erfc}\bigg(\frac{\mu-v_0}{\sigma}\bigg)
\textrm{Erfc}\bigg(\frac{\mu-v_0}{\sqrt{r}\sigma}\bigg)\nonumber\\
&&+\lim_{v_b\to\infty}\bigg(\frac{\sqrt{\pi}}{r}\int_{(\mu-v_0)/(\sqrt{r}\sigma)}^{(\mu+r(v_b-v_{t})/(\sqrt{r}\sigma)}\;dx
e^{x^2}\textrm{Erfc}(x)-\Delta t\bigg)+\overline{\Delta t}+\tau_r\;.
\end{eqnarray}
\end{widetext}
Eq. (\ref{nu0_renomalized}) is well defined and finite when $v_b\to\infty$, since the logarithmic divergence in the integral at the second line cancels the logarithmic divergence in $\Delta t$ exactly. 

The renormalized probability density is given by
\begin{widetext}
\begin{eqnarray}
P_{01}(v)&=&\frac{\nu_0}{\sigma}\;e^{-\frac{1}{\sigma^2}(v-\mu)^2}\;\bigg(2\int_{\frac{max(v,v_r)-\mu}{\sigma}}^{\frac{v_0-\mu}{\sigma}}\;
dxe^{x^2}+\sqrt{\frac{\pi}{r}}e^{(1+\frac{1}{r})\frac{1}{\sigma^2}(v_0-\mu)^2}
\textrm{Erfc}\bigg(\frac{\mu-v_0}{\sqrt{r}\sigma}\bigg)\bigg)\;,\nonumber\\
P_{02}(v)&=&\frac{\nu_0}{\sigma}\sqrt{\frac{\pi}{r}}\;e^{\frac{1}{r\sigma^2}(\mu+r(v-v_{t}))^2}
\textrm{Erfc}\bigg(\frac{\mu+r(v-v_{t})}{\sqrt{r}\sigma}\bigg)\;.
\end{eqnarray}
\end{widetext}
It satisfies the normalization condition $$\lim_{v_b\to\infty}\bigg(\int_{-\infty}^{v_b}P_0(v)\;dv-\nu_0\Delta t\bigg)+\nu_0(\tau_r+\overline{\Delta t})=1\;.$$

\begin{figure}[tb]
 \begin{center}
 \includegraphics[width=\columnwidth]{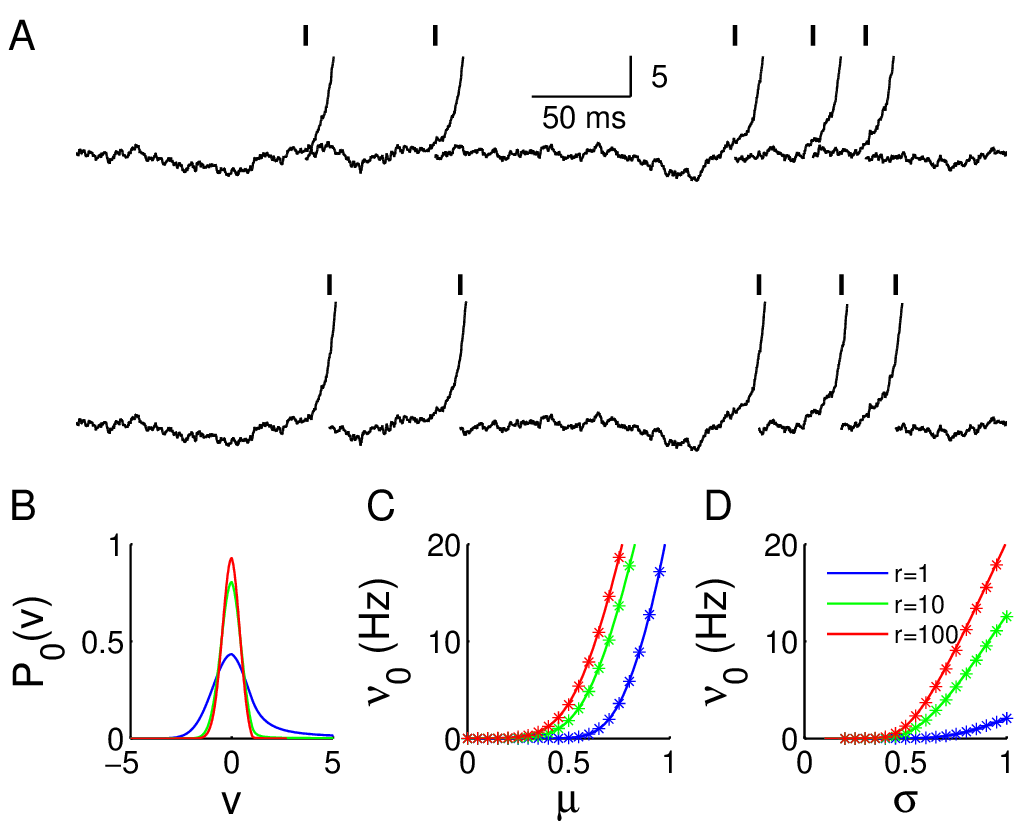}
\end{center}
 \caption{\label{fig_str}{\bf Spike time renormalization procedure and
 its impact on the stationary response.}
 A, $V(t)$ trajectories with spike time renormalization. Upper: $v_{b}=10$; Lower: $v_{b}=100$.  The vertical bars represent renormalized spike trains. Note that the trajectory for $v_{b}=100$ is not fully shown during spike generation.
 B, Probability density with spike time renormalization.
 C, Stationary firing rate for different $r$ as a function of $\mu$ with $\sigma=0.3$. D, Stationary firing rate for different $r$ as a function of $\sigma$ with $\mu=0$.  The solid lines are theoretical results and asterisks are from numerical simulation. }
\end{figure}

In simulating the renormalized $r-\tau$ model, one first chooses a large but finite $v_b$. When the MP reaches $v_b$ at time $t_b$, reset the voltage to $v_r$ and the spike time $t_s$ is given by $t_s=t_b-\Delta t+\overline{\Delta t}$. After a refractory time $\tau_r$, continue the simulation. For the definition of Gaussian white noise in the renormalized version of the model, we assume the following  ``multiverse noise'' picture:  for each cell we assume an countable infinite set of noise realizations $\eta_i(t)$,  then with each spike and reset we jump to the next branch of the multivalued 
noise process, $\eta_i(t) \to \eta_{i+1}(t)$. This is illustrated in Fig. \ref{fig_str}A.  Fig. \ref{fig_str}B, C and D show the renormalized probability density and stationary firing rate for different $r$.
%%%%%%%%%%%%%%%%%%%%%%%%%%%%%%%%%%%%%%%%%%%
%%%%%%%%%%%%%%%%%%%%%%%%%%%%%%%%%%%%%%%%%%%%
We see the simulation results for firing rate agree with the theoretical results.
There are two other ways to define the noise input after resetting into the past:  ``continuous" noise and unique frozen noise. With continuous noise there are no corresponding sample paths that one can track by ``continuation" when changing parameters; with unique frozen noise there exist finite time absorbing loops that the trajectory will not extend to infinity, especially when there is some step-like change in the input.  ``Multiverse" noise avoids both problems and just corresponds with the multivalued voltage trace. In addition, real cells never see the same noise again as they do not time travel. Note that the definition of noise during the MP reset does not influence the FPE, which describes the evolution of MP over time before reaching the absorbing boundary. See supplemental material for more details about numerical simulation.

%%%%%%%%%%%%%%%%%%%%%%%%%%%%%%%%
\subsubsection*{Linear response with spike time renormalization}
%%%%%%%%%%%%%%%%%%%%%%%%%%%%%%%%
Now we apply the spike time renormalization procedure to the linear
response of the $r-\tau$ model. First note that in the renormalized model the spike time is an interval $\Delta t-\overline{\Delta t}$ before the
MP reaching the absorbing boundary $v_b$, which implies
\begin{eqnarray}\label{nu1str}
\nu(t)&=J(v_b,t+\Delta t-\overline{\Delta t})\\
&=-D\partial_v P(v_b,t+\Delta t-\overline{\Delta t})
\end{eqnarray}
for current coded signals and
\begin{eqnarray}
\nu(t)=J(v_b,t+\Delta t-\overline{\Delta t})\nonumber\\
=-(D+\varepsilon\sigma \cos(\omega(t+\Delta t-\overline{\Delta t})))\times\nonumber\\
\partial_v P(v_b,t+\Delta t-\overline{\Delta t})
\end{eqnarray}
for noise coded signals.
This introduces an additional factor $\exp(-i\omega\Delta t+i\omega\overline{\Delta t})$ into the unrenormalized
response function $\nu_1(\omega)$. 

\begin{figure}[tb]
 \begin{center}
 \includegraphics[width=\columnwidth]{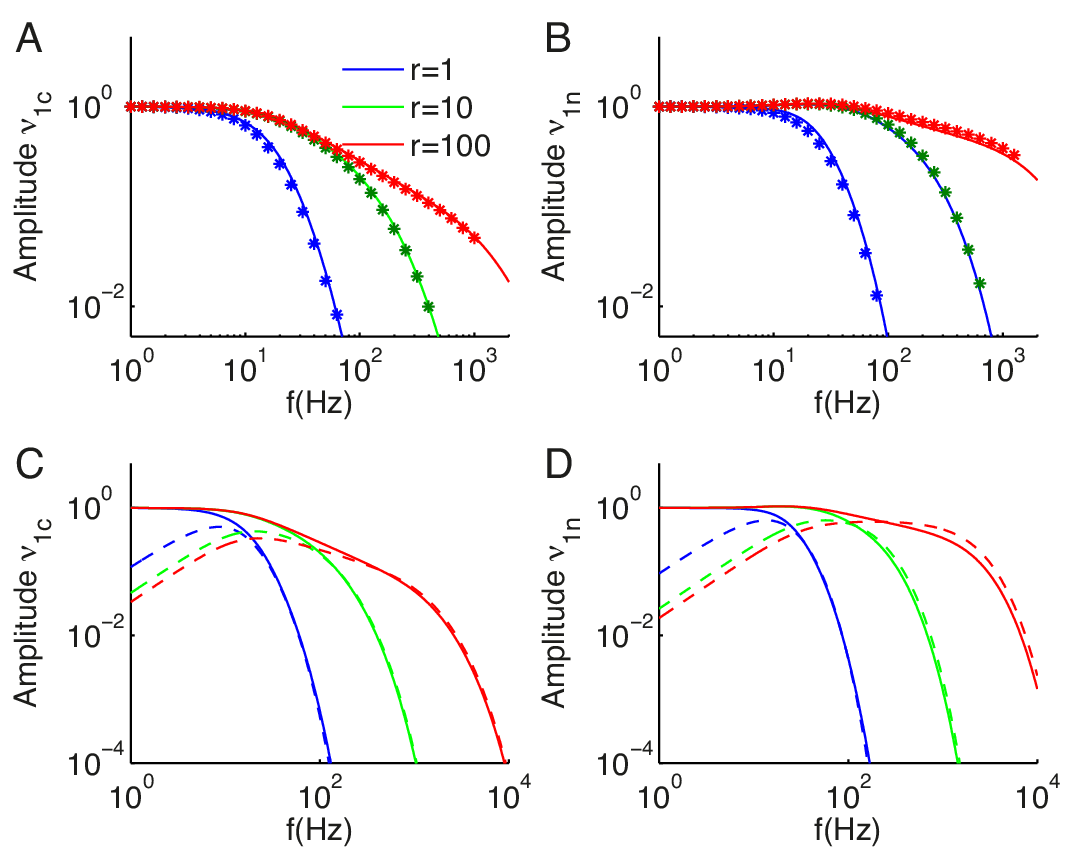}
 \end{center}
 \caption{ \label{fig_nu1renormalized}
{\bf  Renormalized transmission functions and the high frequency behavior.} A and B, renormalized transmission functions for current coded signals and noise coded signals with r=1 10, and 100, respectively.  The asterisks represent results from numerical simulation. C and D,  high frequency behavior of the renormalized linear response for current coded signals and for noise coded signals with r=1 10, and 100, respectively.
The dashed lines are from asymptotic approximation Eq. (\ref{nu1app_theory}) and asterisks are from numerical simulation.  $\nu_0=5\;\textrm{Hz}$.}
\end{figure}

Taking this into account, and substituting $\tau_r^{'}=-\Delta t+\overline{\Delta t}+\tau_r$ into Eq.
(\ref{nu1clow-large-vb}-\ref{nu1nlow-large-vb}), we obtain
\begin{widetext}
\begin{eqnarray}
\nu_{1c}(\omega)&=&\frac{\nu_0}{\sqrt{D}}\frac{i\omega e^{i\omega \overline{\Delta t}}}{(1-i\omega)(1+i\omega/r)} 
\frac{(1+1/r)(\psi_1\tilde{P}_{01}-\sqrt{D}\Phi_1\tilde{P}^{'}_{01})-
(1+i\omega/r)\Phi_1(v_r)e^{\Delta_0}}{\psi_1(v_r)e^{\Delta_0+i\omega(\overline{\Delta t}+\tau_r)}-\sqrt{D/r}(\phi_{12}\psi_1^{'}-
\phi_{12}^{'}\psi_1)e^{x_1^2/4}}
\;,\label{nu1crenormalized}\\
\nu_{1n}(\omega)&=&\frac{\nu_0}{D}\frac{i\omega(i\omega-1) e^{i\omega \overline{\Delta t}}}{(2-i\omega)(2+i\omega/r)}
\frac{(1+1/r)(\frac{i\omega}{1-i\omega} \Phi_1 \tilde{P}_{01}
+2\sqrt{D}\Upsilon \tilde{P}_{01}^{'})
+(2+i\omega/r)\Upsilon(v_r)e^{\Delta_0}}
{\psi_1(v_r)e^{\Delta_0+i\omega(\overline{\Delta t}+\tau_r)}-\sqrt{D/r}(\phi_{12}\psi_1^{'}-
\phi_{12}^{'}\psi_1)e^{x_1^2/4}}\;.\label{nu1nrenormalized}
\end{eqnarray}
\end{widetext}
since the contribution from $\nu_1^{High}(\omega)$ parts approaches zero when $v_b\to \infty$.
Therefore by spike time renormalization, the response functions $\nu_1(\omega)$ are
independent of $v_b$, i.e., the boundary dependence and boundary induced
artifacts are eliminated completely from the response functions. 
Fig. \ref{fig_nu1renormalized}A and B show the theoretical and simulation results, and we see the artifactual behavior at high frequency in the nonrenormalized case due to $\nu_1^{High}(\omega)$ parts disappear.
%%%%%%%%%%%%%%%%%%%%%%%%%%%%%%%%%%%%%%%%%%%%%%%%%%%%%

%%%%%%%%%%%%%%%%%%%%%%%%%%%%%%%%%%%%%%%%%%%%%%%%%%%%%
%%%%%%%%%%%%%%%%%%%%%%%%%%%%%%%%%%%%%%%%%%%%%%%%%%%%%
\subsection*{Limit behavior}
%%%%%%%%%%%%%%%%%%%%%%%%%%%%%%%%%%%%%%%%%%%%%%%%%%%%%
\subsubsection*{High frequency behavior: exponential decay}
%%%%%%%%%%%%%%%%%%%%%%%%%%%%%%%%%%%%%%%%%%%%%%%%%%%%%
The high frequency behavior of the renormalized $r-\tau$ model is
obtained by applying the large $\omega$ expansion for the parabolic
cylinder functions to Eq. (\ref{nu1crenormalized}-\ref{nu1nrenormalized}), which is given in the supplemental material. We then obtain
\begin{widetext}
\begin{eqnarray}\label{nu1app_theory}
\nu_{1c}(\omega)&\propto&\frac{1} {1+i\omega/r}
\bigg(\frac{\bar{P}_{01}}{\sqrt{r}}-\frac{i\sqrt{D}}
{\sqrt{i\omega-1}}\tilde{P}_{01}^{'}\bigg)\exp\bigg(-\frac{\pi}{4}\frac{\omega}{r}\bigg)\;,\nonumber\\
\nu_{1n}(\omega)&\propto&\frac{1} {2+i\omega/r}
\bigg(2\sqrt{D}\tilde{P}_{01}^{'}+i\sqrt{i\omega/r}\bar{P}_{01}\bigg)\exp\bigg(-\frac{\pi}{4}\frac{\omega}{r}\bigg)\;,
\end{eqnarray}
\end{widetext}
where $\bar{P}_{01}(v)\equiv\sqrt{r}\tilde{P}_{01}(v)$. When $r\to
\infty$, $\bar{P}_{01}(v_0)\to \sqrt{\frac{\pi}{2}}$ and
$\tilde{P}^{'}_{01}(v_0)\to -\frac{1}{\sqrt{D}}$, so
$\left|\frac{\bar{P}_{01}(v_0)}{\sqrt{D}\tilde{P}^{'}_{01}(v_0)}\right|\to
\sqrt{\frac{\pi}{2}}$.  The approximations, with the complete
expressions given in supplementary material, agree well with the
exact behavior of $\nu_1(\omega)$ for high signal frequencies, as
shown in Fig. \ref{fig_nu1renormalized}C and D.

For noise coded signals, $\nu_{1n}(\omega)$ depends essentially
only on $\omega/r$ for large $\omega$, and decays as
\begin{eqnarray}
\nu_{1n}(\omega)\propto
\frac{1}{\sqrt{\omega/r}}\exp(-\frac{\pi}{4}\omega/r)\;.
\end{eqnarray}
$\nu_{1c}(\omega)$ behaves slightly differently for small and large $r$. 
For small $r$, one obtains
\begin{eqnarray}
\nu_{1c}(\omega)\propto
\frac{1}{\omega/r}\exp(-\frac{\pi}{4}\omega/r)\;,
\end{eqnarray}
while for large $r$ one obtains
\begin{eqnarray}
\nu_{1c}(\omega)\propto
\frac{1}{\sqrt{\omega}}\exp(-\frac{\pi}{4}\omega/r)\;.
\end{eqnarray}
We see that for noise coded signals the cutoff frequency is
determined solely by the shorter time constant $\tau/r$, that is, by
the AP onset dynamics. As a consequence, the cutoff frequency $f_c$
for noise coded signals follows $f_c\propto r$ and completely
dissociates from the membrane time constant $\tau$, which was previously conjectured in \cite{Naundorf2007}
based on dimensional analysis. In the LIF
model $r$ is infinite large, so the response function shows no
attenuation at high frequency for noise coded signals. 

For current coded signals, $|\nu_{1c}(\omega)|$ is also amplified for
increasing $r$, but is constrained by the membrane time constant and
approaches the behavior of the LIF neurons in the large $r$ limit.
Therefore, fast AP onset can enhance the response speed for noise
coded signals more significantly than for current coded signals
in the case of white noise. In order to realize a high cutoff
frequency for current coded signals as observed in experiments,
other factors, such as the correlation time of synaptic noise, need
to be taken into account \cite{wei_wolf2012}.

In the supplementary material we present the linear responses in the low rate limit.  The linear responses decay as a combination of power law and exponential decay with the increase of signal frequency. When $r$ is large, the $r-\tau$ model behaves like a low-pass filter with the cutoff frequency insensitive to r.  

%%%%%%%%%%%%%%%%%%%%%%%%%%%%%%%%%%%%%%%%%%%%%%%%%%%%%
\subsubsection*{Small $r$ limit: a new kind of perfect integrator}
%%%%%%%%%%%%%%%%%%%%%%%%%%%%%%%%%%%%%%%%%%%%%%%%%%%%%
By taking $r=0$ in the model, the dynamics of MP
will realize a Brownian motion with a drift term $\mu-v_0$ when
$v>v_0$. In this special case our model resembles the perfect
integrator model \cite{Gerstein1964}, also called the simplest
IF model \cite{Knight1972a}, but with a soft
boundary at $v=v_0$, in the sense that the probability of finding
the MP lower than $v_0$ decays as
$e^{-(v-\mu)^2/\sigma^2}$. In the perfect integrator model the MP undergoes a Brownian motion below the threshold with the input current as a
driving force. The linear response of the perfect integrator model
has been obtained analytically \cite{Bulsara1994,Fourcaud2002}. One
drawback of that model is that the stationary firing rate is zero
when the mean input current is zero, no matter how strong the synapse
noise is. But the cortical circuits usually sustain in a so called
balanced state, where the mean input current to a neuron is near
zero from cancelation between excitatory and inhibitory synaptic
inputs and individual neurons are driven to fire mainly by synaptic
noise \cite{Somplinsky1996}. Note that a reflecting boundary at the resting potential was
introduced in \cite{Fusi1999}.

We obtain the stationary and linear responses by taking the $r\to 0$ limit for the $r-\tau$ model, 
as presented in the supplementary material. 
We find that the model
neuron can be driven to fire by both the mean input current and the
synaptic noise, more realistic compared with the perfect integrator
model. The high frequency behavior is identical to that of the LIF
model, due to the finite absorbing boundary. For the perfect
integrator model, there is a complementary relation between
$\nu_{1c}$ and $\nu_{1n}$ \cite{Pressley2009}, which is not held any
more when a soft boundary is added when $v<v_0$.

%%%%%%%%%%%%%%%%%%%%%%%%%%%%%%%%%%%%%%%%%%%%%%%%
\subsection*{Step response}
\begin{figure}[!ht]
 \begin{center}
 \includegraphics[width=\columnwidth]{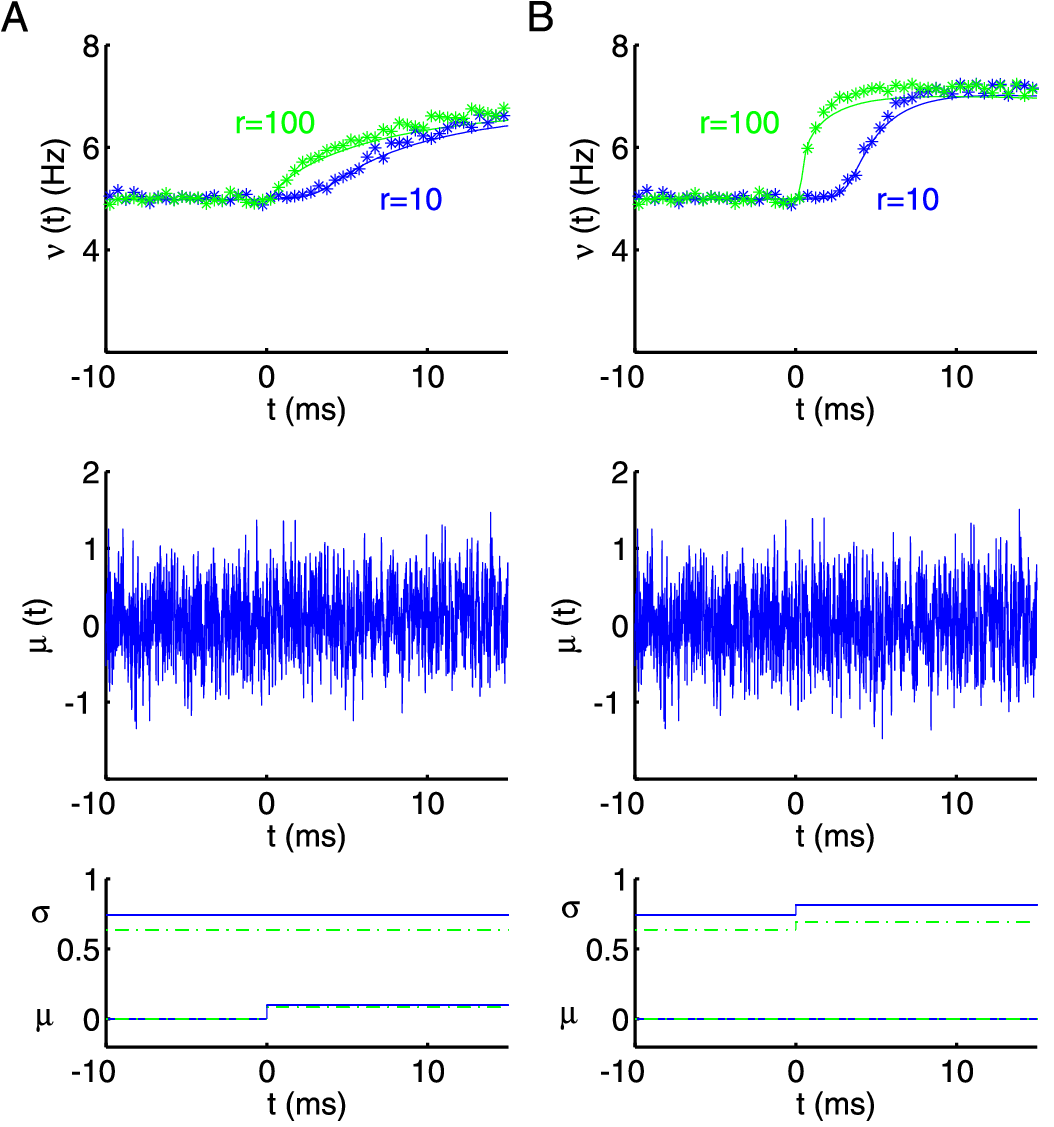}
  \end{center}
 \caption{ \label{fig_step}
{\bf Instantaneous population firing rate response for a step
change in the mean input or noise amplitude.}  A, a step change in the mean input at time zero; B, a step change in the noise amplitude 
at time zero. Bottom row: indiction of a step change in the mean input (Left) and noise amplitude; Middle row: illustration of noisy input current with step changes; Top row: firing rate $\nu(t)$ changes from $5\;\textrm{Hz}$ to $7\;\textrm{Hz}$.  }
\end{figure}

%%%%%%%%%%%%%%%%%%%%%%%%%%%%%%%%%%%%%%%%%%%%%%%%
The linear response for a small step change $\varepsilon \Theta(t)$,
where $\Theta(t)$ is the Heaviside step function, on the mean input
current or on the noise level can be calculated with the response
function,
\begin{eqnarray}\label{step_response}
\nu_{c}(t)=\varepsilon\frac{1}{2\pi}\int_{-\infty}^{+\infty}H(\omega)\bar{\nu}_{1c}(\omega)e^{i\omega t}d\omega\;,\nonumber\\
\nu_{n}(t)=\varepsilon\frac{\sigma}{2\pi}\int_{-\infty}^{+\infty}H(\omega)\bar{\nu}_{1n}(\omega)e^{i\omega
t}d\omega\;,
\end{eqnarray}
Here the bar on $\bar{\nu}_{1}(\omega)$ represents the complex
conjugate and
\begin{eqnarray}
 H(\omega)=\pi\delta(\omega)-i/\omega
\end{eqnarray}
is the Fourier transform of the Heaviside step function. In Fig.
\ref{fig_step} we show both the theoretical and numerical
simulation results.
%%%%%%%%%%%%%%%%%%%%%%%%%%%%%%%%%%%%%%%%%%%%%%%
%%%%%%%%%%%%%%%%%%%%%%%%%%%%%%%%%%%%%%%%%%%%%%%
The response is much faster for noise coded signals
than for mean current coded signals in the white noise
approximation for synaptic noise, which was suggested by experiments
\cite{Silberberg2004}. The larger is $r$, the faster is the response
speed of ensemble of neurons. Note that in the LIF model, the onset
rapidness is infinite large and the response function for a noise
coded signal keeps a constant value in the large $\omega$ limit,
therefore leads to a step change in the population firing rate. For neurons
with finite AP onset rapidness, there is no instantaneous component
in the step response. 

The $\overline{\Delta t}$ part in the refractory period needs to satisfy some conditions. By requiring the renormalized linear response reduce to that for the LIF model, we have $\overline{\Delta t}\to 0$ when $r\to\infty$.   Comparing with the definition of $\Delta t$, we define $\overline{\Delta t}\equiv\frac{1}{r}\ln \frac{\mu+r(v_s-v_t)}{\sqrt{rD}}$, where $v_s$ is a finite MP. The backshift in the spike time renormalization satisfies $\Delta t-\overline{\Delta t}=\frac{1}{r}\ln \frac{\mu+r(v_b-v_t)}{\mu+r(v_s-v_t)}$, which has the meaning as the deterministic time for the MP evolving from $v_s$ to the boundary $v_b$. Therefore $v_s$ represents the average MP at the renormalized spike time in the original trajectory. In simulation we used $v_s=5$. This makes sure that the membrane current in the original trajectory at the renormalized spike time is much stronger than $\delta \mu$ and $\delta \sigma$, the step change in $\mu$ and $\sigma$, respectively. This will avoid a possible violation of casualty due to the spike time renormalization, i.e., the effect of step changes in the input appears earlier than the time such changes occurred. A sufficient condition for $\overline{\Delta t}$ is that $ \mu+r(v_s-v_t)\gg  \delta \mu, \delta \sigma$, i.e., $\sqrt{rD}\exp(r\overline{\Delta t})\gg  \delta \mu, \delta \sigma$. 

\begin{figure}[!ht]
 \begin{center}
 \includegraphics[width=\columnwidth]{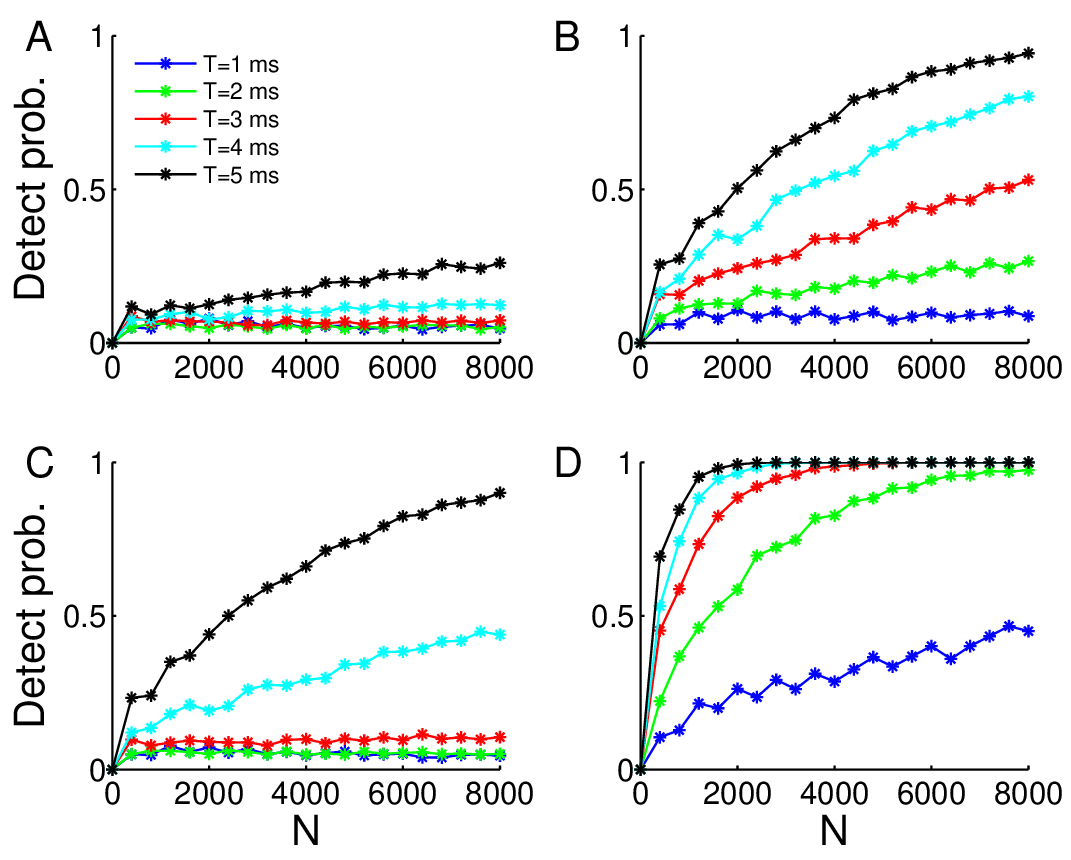}
  \end{center}
 \caption{ \label{fig_step_dect}
{\bf Dependence of step change detection probability on the number of model neurons in the population.}  A and B, for a step change in the mean input current with $r=10$ (A) and 100 (B), respectively;   C and D, for a step change in the noise amplitude with $r=10$ (C) and 100 (D), respectively. The step change in the mean current and noise amplitude are chosen to make the firing rate change from $5\;\textrm{Hz}$ to $9\;\textrm{Hz}$. In each sub-figures, detection probabilities (denoted as Detect prob.) for five time window T=1,2,3,4,5 ms are showed. The neuron number N is varied from 1 to 8000.}
\end{figure}

Fig. \ref{fig_step_dect} shows the detectability of step changes in mean inputs and noise amplitudes when the firing rate changes from 5 to 9 Hz.
%%%%%%%%%%%%%%%%%%%%%%%%%%%%%%%%%%%%%%%%%%%%%%%%%%%

%%%%%%%%%%%%%%%%%%%%%%%%%%%%%%%%%%%%%%%%%%%%%%%%%%%%

As in \cite{Tatjana2011}, we define the detection of step changes within a time t after the step change in the input when the spike count in that interval beyond 95\% confidence level of the pre-step spike count distribution, which is assumed to be binomial.  We see that the detectability is higher for step changes at both the mean current and the noise level when $r$ is larger. 
When the model parameters are fixed, the detectability for a step change in the noise level is much higher than that for a step change in the mean current. 
Fig. \ref{fig_step_dect}D shows that an ensemble of 1000 model neurons with $r=100$ could  detect the step change in the noise amplitude almost surely in less than 5 ms, while 8000 neurons could detect such changes within 2 ms. The detection of a step change in the mean current is almost sure for 8000 neurons with $r=100$ within 5 ms. This further points towards additional factors, such as finite correlation time in the synaptic noise \cite{wei_wolf2012}, contribute to the fast response of cortical neurons as observed in experiments.

\subsection*{Impact of $r$ on the output correlation between two neurons}
\begin{figure}[!ht]
 \begin{center}
 \includegraphics[width=\columnwidth]{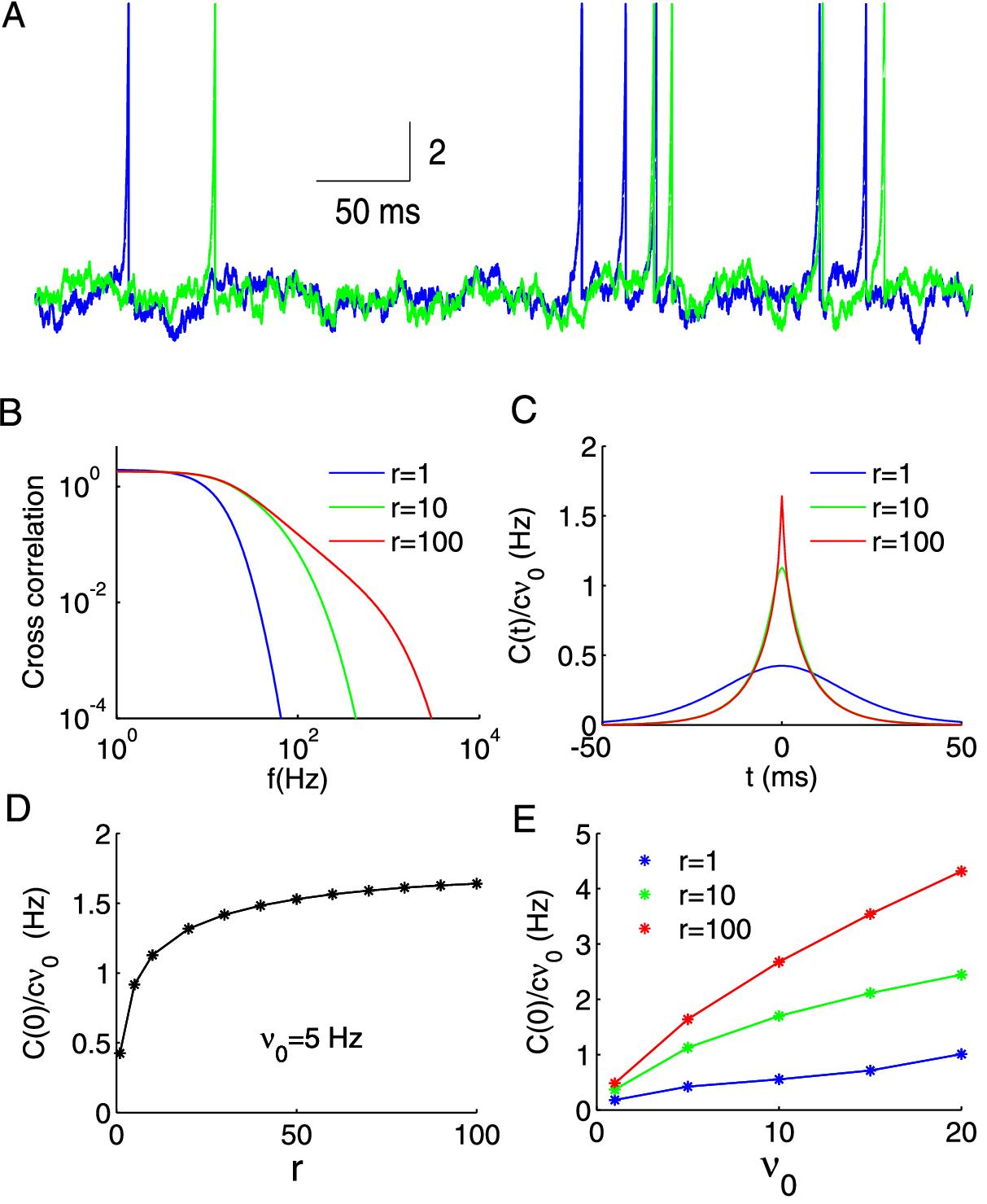}
 \end{center}
 \caption{\label{fig_corre}
{\bf Output correlation of two weakly coupled model neurons.} A,
Trajectories of two neurons receiving a common
noisy inputs. B, Cross correlation of spike trains as a function of
signal frequency. C, Correlation function of the two neurons for
$r=1,\;10,\;100$. D, Influence of $r$ on the peak of correlation
function. E, Dependence of the peak of correlation function on the
stationary firing rate $\nu_0$.}
\end{figure}

The analytical results for the linear response to a current coded
signal can be applied readily to study the stimulus induced
correlation between two model neurons. Two neurons receiving a small
fraction of common white noise in addition to the individual noise
can be described by
\begin{eqnarray}
\tau\dot{v_1}&=&f(v_1)+\mu+\sigma\sqrt{1-c}\;\eta_1(t)+\sigma\sqrt{c}\;\eta_c(t)\;,\nonumber\\
\tau\dot{v_2}&=&f(v_2)+\mu+\sigma\sqrt{1-c}\;\eta_2(t)+\sigma\sqrt{c}\;\eta_c(t)\;,
\end{eqnarray}
where $c$ is the correlation strength. $\eta_1$, $\eta_2$ and
$\eta_c$ are Gaussian white noises each satisfying Eq.
(\ref{white_noise}) and uncorrelated with each other. Trajectories of the two neurons are illustrated in Fig.
\ref{fig_corre}A.
%%%%%%%%%%%%%%%%%%%%%%%%%%%%%%%%%%%%%%%%%%%%%%%%%

%%%%%%%%%%%%%%%%%%%%%%%%%%%%%%%%%%%%%%%%%%%%%%%%%%

The spike trains are defined by $y_{1,2}(t)=\sum
\delta(t-t_{1,2}^{j})$ for the neurons 1 and 2, where $t^j$ is the
time for the $j$th spike. One measure for the correlation between
the two neurons' output is the cross-spectrum of the spike trains,
\begin{eqnarray}
\tilde{S}_{y_1,y_2}(\omega)=\lim_{T\to\infty}\frac{1}{T}\langle
\tilde{y}_1\tilde{y}_2\rangle\;,
\end{eqnarray}
where $T$ is the length of the spike trains and
$\tilde{y}_{1,2}(\omega)$ are the Fourier transform of the spike
trains for the neurons 1 and 2 respectively with the mean
subtracted,
\begin{eqnarray}
\tilde{y}_{1,2}(\omega)=\int_0^{T}dt e^{i\omega
t}(y_{1,2}(t)-\langle y_{1,2}(t) \rangle)\;.
\end{eqnarray}
When $c$ is small, one can shows \cite{Lindner2009}
\begin{eqnarray}\label{cc}
\tilde{S}_{y_1,y_2}(\omega)=c\sigma^2|\nu_{1c}(\omega)|^2\tau\;,
\end{eqnarray}
where $\nu_{1c}(\omega)$ is the linear response function for
current coded signals we have obtained. The inverse Fourier transform
of the cross-spectrum, denoted as $C(t)$, describes the correlation
function of the two spike trains in the time domain. $C(t)/\nu_0$
has a unit of frequency and measures the conditional firing rate of
one neuron that fires a spike with a time delay $t$ after the second
neuron. The dependence on the AP onset rapidness $r$ is shown in
Fig. \ref{fig_corre}B. A faster AP initiation can strongly enhance
the high frequency part in the cross-spectrum, while for low signal
frequencies the impact of $r$ is not significant. From Fig.
\ref{fig_corre}C and D, we see that faster AP initiation can sharpen
the conditional correlation function of two correlated neurons and
increases its peak. The peak of the correlation also increases with
the stationary firing rate (Fig. \ref{fig_corre}D), consistent with
previous experimental and theoretical results
\cite{Rocha2007,Shea-Brown2008,Tchumatchenko2010}.

%%%%%%%%%%%%%%%%%%%%%%%%%%%%%
\section*{Discussion}
%%%%%%%%%%%%%%%%%%%%%%%%%%%%%%
In this work we study analytically the dynamical response of a new
kind of spiking neuron model which includes the AP onset rapidness
$r$ as an adjustable parameter and investigate the relationship between
the AP onset rapidness of individual neurons and the cutoff
frequency of an ensemble of neurons assuming the synaptic noise is a Gaussian white noise.
We propose a renormalization
procedure for spike times to remove the artifacts induced by
the absorbing boundary condition. This procedure leads to a
biologically realistic and boundary independent response function.
We find that at high signal frequencies the renormalized response function decays exponentially.
The cutoff frequency is proportional to the AP onset rapidness $r$
for noise coded signals when $r$ is large, while for current coded signals
it is confined by the membrane time constant.

A linear dynamical response theory of neuronal population coding was
first formulated by Knight in 1972 \cite{Knight1972a}, where the
idea of an ``ideal encoder" was introduced. A signal can be
transmitted faithfully through an ideal encoder, and specifically, the
perfect integrator model was shown to be an ideal encoder. The
framework was generalized in \cite{Gerstner2000}. In these works
artificial noise was used, in which the threshold or the resetting
value was taken randomly. More realistic noise model was applied in
\cite{Brunel1998} to the LIF model. The analytically solving of the
linear response of the LIF model was achieved in \cite{Brunel2001},
which showed that for current coded signals, the transmission
function decays as a power law with the signal frequency in the case
of a Gaussian white noise, but when the finite correlation time in
the synaptic noise was taken into account, the transmission function
has no attenuation at high frequency, therefore behaves as an ideal
encoder. Independently, the linear response of the LIF model was
obtained for both current coded and noise coded signals in the
white noise case in \cite{Lindner2001}, using a method from
\cite{Melnikov1993}. For noise coded signals, the response function
does not decay at high signal frequency even with a white noise,
therefore the LIF neuron is also an ideal encoder in this signal
encoding channel. The dynamical response of cortical neurons to a
step signal was studied experimentally in \cite{Silberberg2004},
which showed the response of cortical neurons to a noise coded
signal is almost instantaneously and is much faster than the
response to a current coded signal.

The concept of ``ideal encoder" was checked for biophysically
realistic models in \cite{Fourcaud2003}. When the details of AP
initiation are included, as in conductance base models and the one
dimensional EIF model, the model neurons behaves as low-passed
filters and the transmission functions decay as power laws. From a
generalized Theta neuron model in which the AP initiation speed of
neurons could be adjusted, the linear response was shown to decay 
as a power law and the cutoff frequency was influenced by the AP
initiation speed  \cite{Naundorf2005}. The impact of different spike
positions was also checked in \cite{Naundorf2005}. It was found that the spike position has
qualitative influence on the high frequency limit, changing the power
law decay from $\omega^{-2}$ to $\omega^{-1}$. In our model, for the
first time, an exponential decay of the response function is
observed when the boundary induced artifacts are eliminated through a spike time renormalization.
Therefore, for biophysical neuron models, there is no ideal encoder
existed, although the cutoff frequency could be large as observed in
experiments \cite{Kondgen2008,Boucsein2009,Higgs2009,Tatjana2011}.

In the Gaussian white noise case, the cutoff frequency for a current
coded signal is confined by the membrane time constant in the
IF type and biophysical realistic models
\cite{Fourcaud2003,Naundorf2005,Fourcaud2005}. A fast AP onset is
not enough to obtain a high cutoff frequency as observed in
experiments. But as shown in \cite{wei_wolf2012}, with the inclusion of a
finite correlation time $\tau_s$ of synaptic noise (a colored
noise), the confinement can be broken and the cutoff frequency
increases with the AP onset rapidness $r$ in the $r-\tau$ model. When
$r\to \infty$, i.e. in the LIF model, the transmission function was
found to be constant in the high frequency limit, with a limit value
$\lim_{\omega\to\infty}\nu_{1c}(\omega)=\frac{A\nu_0}{\sigma}\sqrt{\frac{\tau_s}{\tau_m}}$
for small $\tau_s$ where $A\approx 1.3238$ \cite{Brunel2001}.
Experimentally, the linear response of cortical neurons has been
found to be insensitive to the correlation time \cite{Kondgen2008}.
As shown in \cite{wei_wolf2012}, the response function in the $r-\tau$ model
is indeed insensitive with $\tau_s$ when $\tau_s$ is not quite small
($\tau_s\ge 5\;\textrm{ms}$, the range explored in
\cite{Kondgen2008}) and $r$ is large ($\sim 100$).

Our results provide the basis for clarifying the relation between
collective dynamics of a network and the AP initiation speed of
individual neurons. One important future direction is to study
the linear response with a colored noise analytically by
generalizing the method in \cite{Brunel2001,Fourcaud2002} for LIF neurons. Note that the stationary response of the LIF neurons receiving correlated noisy synaptic inputs has been studied theoretically for both short and long synaptic correlation time limits \cite{bote2002,bote2008}. An
investigation of more general piecewise linear models will also be
important. For example, a piecewise linear bistable system with two
stable fixed points and one unstable fixed point has been introduced
as the nullcline of the Mckean model, a caricature of the
FitzHugh-Nagumo model \cite{Mckean}. The bistable system is also an
important model system for the research of stochastic resonance
\cite{Longtin1993}. The method used here can be generalized to such
a system and provides an analytical investigation of stochastic
resonance in such a bistable system.

The theoretical results presented here and in \cite{wei_wolf2012} point out some experimental
directions. First, the $r$ dependence of the cutoff frequency of
the linear response has been recently tested directly and confirmed our predictions \cite{maxim2013}. The dependence of the pair correlation on $r$ can also be tested in similar experiments. Second, the different behavior of the linear
response to mean current and noise coded signals in the white
noise case indicates a differentiation between these two signal
encoding channels in the small correlation time limit $\tau_s\to 0$.
This can be checked in experiments by applying correlated noise with
a very small correlation time $\tau_s\le 1\; \textrm{ms}$. Third,
the asymptotic behavior of the transmission function decays
exponentially, while in other models a power law decay was usually
found. This can be tested in experiments with more accurately
measured high frequency response.

%%%%%%%%%%%%%%%%%%%

\section*{Acknowledgements}
This work was supported by the Deutsche Forschungsgemeinschaft (DFG, German Research Foundation) 436260547 in relation to NeuroNex (National Science Foundation 2015276) and under Germany's Excellence Strategy -- EXC 2067/1 -- 390729940, by the DFG -- SFB 1690/1 -- B03, SFB 1286 -- C02 and DFG -- Project-ID 430156276 -- SPP 2205. This work was further supported by a Research Grant from HFSP (Ref.-No: RGP025/2023), and by the Niedersächsisches Vorab of the VolkswagenStiftung through ZN3420 and through the Göttingen Campus Institute for Dynamics of Biological Networks (ZN3326 \& ZN3371). FW acknowledges further support by the Center for Biostructural Imaging of Neurodegeneration, Göttingen, Germany.

\bibliography{ref_2piece.bib}

\end{document}